\documentclass[11pt,letterpaper]{article}
\usepackage[margin=1in]{geometry}
\usepackage[T1]{fontenc}
\usepackage{lmodern}
\usepackage{amsmath,amssymb,amsthm}
\usepackage{microtype}
\usepackage{booktabs}
\usepackage{needspace}
\usepackage{tikz}
\usepackage[font=small,labelfont=bf,labelsep=period]{caption}
\usepackage[hidelinks]{hyperref}

\hypersetup{
  pdftitle={A four-thirds bound for short trail decompositions of half-integral TSP points},
  pdfauthor={Rajat Bhattacharjee},
  pdfsubject={Metric traveling salesman problem and the subtour LP},
  pdfkeywords={metric TSP, integrality gap, half-integral points, square points, perfect matchings},
  pdflang={en-US}
}

\newtheorem{theorem}{Theorem}
\newtheorem{lemma}[theorem]{Lemma}
\newtheorem{corollary}[theorem]{Corollary}
\newtheorem{proposition}[theorem]{Proposition}

\newcommand{\EE}{\mathbb{E}}
\newcommand{\doi}[2]{\href{https://doi.org/#1}{#2}}

\title{\bfseries A four-thirds bound for short trail decompositions\\
       of half-integral TSP points}
\author{Rajat Bhattacharjee}
\date{December 2026}

\makeatletter
\renewcommand{\@maketitle}{%
  \begin{center}
    {\LARGE\@title\par}\vspace{.8em}
    {\large\@author\par}\vspace{.35em}
    \@date
  \end{center}}
\makeatother

\begin{document}
\maketitle

\begin{abstract}
We prove that the subtour LP integrality gap for metric TSP instances with an optimal half-integral square point is exactly $4/3$, improving the $10/7$ bound of Boyd and Sebő. In such a point the edges of value $1/2$ form vertex-disjoint four-cycles. More generally, let $x$ be a half-integral subtour LP point. If the edges of the four-regular multigraph $2x$ partition into closed trails of length at most four, there is a distribution over spanning Eulerian tours on the support of $x$ with expected multiplicities exactly $4x/3$. The two copies of an edge of value one may lie on different trails. Given the partition and metric costs $w$, one minimum-weight perfect matching suffices to find a Hamiltonian cycle of cost at most $4(w\cdot x)/3$. The short-trail condition is incomparable with the cycle-cut condition of Jin, Klein and Williamson. For every $s\ge 6$ we give a metric instance on $4s$ vertices whose unique LP optimum is a half-integral square point outside the cycle-cut class with $6s$ positive entries.
\end{abstract}

\section{Introduction and main result}
\label{sec:intro}
For metric costs $w$ on the complete graph $K_V$, let $\mathrm{OPT}(w)$ be the minimum cost of a Hamiltonian cycle. The subtour LP minimizes $w\cdot x$ over the points
\[
 x\in[0,1]^{E(K_V)},\qquad x(\delta(v))=2\ (v\in V),\qquad x(\delta(S))\ge2\ (\varnothing\ne S\subsetneq V),
\]
where $n=|V|\ge3$ and $\delta(S)$ is the cut of $S$. Write $\mathrm{LP}(w)$ for its value. The four-thirds conjecture~\cite[Conjecture~1]{bs} says that the integrality gap, the supremum of $\mathrm{OPT}(w)/\mathrm{LP}(w)$, is $4/3$. Karlin, Klein and Oveis Gharan~\cite{kkogap} improved Wolsey's $3/2$ upper bound~\cite{wolsey} to $3/2-\varepsilon$ for some $\varepsilon>0$.

A point is \emph{half-integral} if its positive entries are $1/2$ or one. Such optima attain the worst ratio, strictly below $4/3$, for each $6\le n\le16$~\cite[Table~4]{chp} and give ratios tending to $4/3$ (Section~\ref{sec:donuts}). Boyd and Seb\H{o}~\cite[Conjecture~3]{bs} conjecture that restricting to half-integral LP vertices leaves the gap unchanged. Schalekamp, Williamson and van Zuylen~\cite[Conjecture~2]{swz} conjecture that the gap is unchanged when restricted to costs admitting a common optimum of the fractional $2$-matching and subtour LPs.

Call edges of value $1/2$ \emph{half-edges} and those of value one \emph{unit edges}. For a half-integral point $x$, the loopless multigraph $G=2x$ has $2x_e$ copies of $e$ and is four-regular and four-edge-connected. A \emph{short-trail partition} divides its edge copies into closed walks of length at most four, with no copy used twice. A nonsimple four-edge trail splits into two \emph{digons} (parallel pairs).

An \emph{Eulerian tour} or \emph{tour} is a connected spanning Eulerian multigraph on support edges, with multiplicities $m_e$.

\Needspace{6\baselineskip}
\begin{theorem}\label{thm:main}
If $x$ is a half-integral subtour LP point and $2x$ admits a short-trail partition, then there is a distribution on Eulerian tours with
\[
  \EE[m_e]=\frac{4}{3} x_e \qquad(e\in E(K_V)).
\]
Given the partition and rational metric costs $w$, a deterministic algorithm finds a Hamiltonian cycle of cost at most $\tfrac{4}{3} w\cdot x$ using at most one minimum-weight perfect matching. It uses $O(n^2\log n)$ arithmetic operations and comparisons and runs in polynomial time in the bit model.
\end{theorem}

\Needspace{5\baselineskip}
\begin{corollary}\label{cor:short}
If the half-edges form vertex-disjoint triangles and squares, both conclusions of Theorem~\ref{thm:main} hold. The algorithm takes only $x$ and $w$ as input.
\end{corollary}
\begin{proof}
Trace the cycles and pair the copies of each unit edge into a digon. This takes $O(n)$ time given the support, or $O(n^2)$ including a scan of a dense input.
\end{proof}

\Needspace{7\baselineskip}
A \emph{half-integral square point}, or simply a \emph{square point} here, is a half-integral subtour LP point whose half-edges form vertex-disjoint four-cycles. Unit paths may have arbitrary length. When every vertex lies on a square, these are precisely the half-integral Boyd--Carr points~\cite{bs}.

\begin{corollary}[Half-integral square points]\label{cor:squares}
The subtour LP integrality gap for metric instances admitting an optimal half-integral square point is exactly $4/3$.
\end{corollary}

\begin{proof}
For any metric $w$ and optimal square point $x$, the tours in Corollary~\ref{cor:short} have mean cost $4(w\cdot x)/3$. Some tour costs at most this much, and shortcutting does not increase its cost. This improves the $10/7$ upper bound of Boyd and Seb\H{o}~\cite{bs} to $4/3$. Proposition~\ref{prop:donuts} certifies optimal square points on their $k$-donuts with ratios tending to $4/3$.
\end{proof}

Corollary~\ref{cor:squares} leaves the general half-integral case open. Boyd and Carr~\cite[proof of Theorem~5]{bc} map any subtour LP vertex to a point whose fractional edges form disjoint four-cycles. Even a half-integral input can yield $1/4$ and $3/4$~\cite{bs}, so the output need not be a square point.

\paragraph{Proof idea.}
Boyd and Carr~\cite[Theorem~10]{bc} proved the triangle case for subtour LP vertices. They contract disjoint triangles and replace each unit path by a weighted edge. In the resulting bridgeless cubic multigraph, Naddef and Pulleyblank~\cite[Theorem~4(ii)]{np} give a perfect matching of weight at most one third of the total. We retain Boyd and Carr's matching step and triangle rule.

For squares we use two different pairings of the corners. Split nonsimple four-trails into digons, split each vertex along its two visits and replace each digon by a unit edge (Section~\ref{sec:pairing}). Unless a single unit cycle remains, this gives disjoint triangles and squares, called \emph{sites}, joined by unit paths.

Why do squares need a different argument? The target mean of $2/3$ per side allows two sides per triangle in every tour. Connecting a square internally takes at least three sides, yet the mean is only $4\cdot(2/3)=8/3$. Some tours must therefore connect corners by paths outside the square.

We plan these connections before choosing which unit paths to double. Shrink the sites to vertices and smooth each square into two links, preserving connectivity and bridgelessness (Section~\ref{sec:search}). A search branches at triangles and visits each square twice. Label its corners cyclically so the first link pairs $a$ with $b$ and the second runs from $c$ to $d$. We always connect $a$ to $b$. By the second visit we have reached $a,b,c$, so we need only attach $d$ to $c$ or $a$. We can even omit both sides at $c$.

The complementary pairing of $a,d$ and $b,c$ gives a bridgeless cubic multigraph with one external edge per unit path. Its perfect matchings admit a distribution with edge marginals $1/3$. Use each matched path twice and each other path once, giving mean $1+1/3=4/3$. Each site multiplicity is one minus an indicator or a sum of two indicators (Section~\ref{sec:lift}). Both give mean $2/3$. Projection gives mean $4x/3$, and the affine cost formula reduces optimization to one matching (Section~\ref{sec:one-matching}).

\paragraph{Relation to other rounding results.}
For metric TSP with a half-integral optimum, Karlin, Klein and Oveis Gharan~\cite{kko} obtained an expected approximation ratio of $1.49993$. Gupta et~al.~\cite[arXiv v2, Theorem~1.1]{gupta} report $1.49842$ in their revised analysis. Klein and Taziki~\cite{kt} obtained $1.49776$. M\"omke and Svensson~\cite{ms} proved $4/3$ for graphic TSP with a half-integral optimum. Theorem~\ref{thm:main} allows general metric costs under the short-trail hypothesis.

\Needspace{6\baselineskip}
For half-integral points Jin, Klein and Williamson~\cite{jkw} obtain $4/3$ when every nonsingleton shore of a tight cut (capacity two) is a union of two smaller tight shores. This cycle-cut condition and ours are incomparable even at unique LP optima (Proposition~\ref{prop:incomparable}). The $4/3$ results of Villa, Vercesi, Barta and Mastrolilli require an LP optimum with at most $n+6$~\cite{villa6} or $n+8$~\cite{villa8} positive entries. For each $s\ge6$, Section~\ref{sec:squares} gives a unique LP optimum outside the cycle-cut class with $s$ squares and $n+2s$ positive entries. The smallest has $24$ vertices.

A related bound holds without the parity requirement. For every half-integral subtour point $x$, Carr and Ravi~\cite{cr} showed that $4x/3$ dominates a convex combination of $2$-edge-connected spanning multigraphs. Boyd et~al.~\cite{boydetal} gave an algorithmic proof. For square points whose support is cubic and $3$-edge-connected after suppressing degree-two vertices, Haddadan and Newman~\cite[Theorem~1.2]{hn2} proved this dominance for $9x/7$. Under the short-trail hypothesis, Theorem~\ref{thm:main} achieves $4x/3$ exactly with every degree even.

In degree-cut instances only cuts isolating one vertex are tight. For even $n$, Klein and Taziki~\cite{kt} improved the $31/21$ bound of Haddadan and Newman~\cite{hn} to $1.4671$. Their bound for odd $n$ is $1.4671+O(1/n)$. Section~\ref{sec:regular} gives a family of non-Hamiltonian four-regular degree-cut supports of unbounded order and both parities where Theorem~\ref{thm:main} gives $4/3$. These points are nonextreme, with only $n$ tight degree equations on $2n$ positive entries.

\begin{figure}[!htb]
\centering
\begin{minipage}[c]{.52\linewidth}
\centering
\begin{tikzpicture}[line cap=round,line join=round,scale=.94,
  rung/.style={line width=1.65pt}]
  \foreach \k in {0,...,4}{
    \pgfmathtruncatemacro{\nextvertex}{mod(\k+1,5)}
    \draw[line width=.6pt] (90+72*\k:1.3)--(90+72*\nextvertex:1.3)
                 (90+72*\k:.62)--(90+72*\nextvertex:.62);
    \draw[rung] (90+72*\k:1.3)--(90+72*\k:.62);
    \fill (90+72*\k:1.3) circle (1.8pt) (90+72*\k:.62) circle (1.8pt);
  }
  \draw[->,thick] (1.8,0)--(3.2,0);
  \begin{scope}[xshift=5cm]
    \foreach \k in {0,...,4}{
      \draw[line width=.6pt] (94+72*\k:1.35)--(158+72*\k:1.35)
                   (98+72*\k:.65)--(154+72*\k:.65);
      \draw[rung] (94+72*\k:1.35)--(98+72*\k:.65);
      \draw[rung] (158+72*\k:1.35)--(154+72*\k:.65);
    }
  \end{scope}
\end{tikzpicture}
\end{minipage}\hfill
\begin{minipage}[c]{.46\linewidth}
\captionsetup{justification=raggedright}
\caption{In the pentagonal prism, thin rim edges have value $1/2$ and thick rungs have value one. The five squares on the right partition the edge copies of $2x$.}
\label{fig:prism}
\end{minipage}
\end{figure}
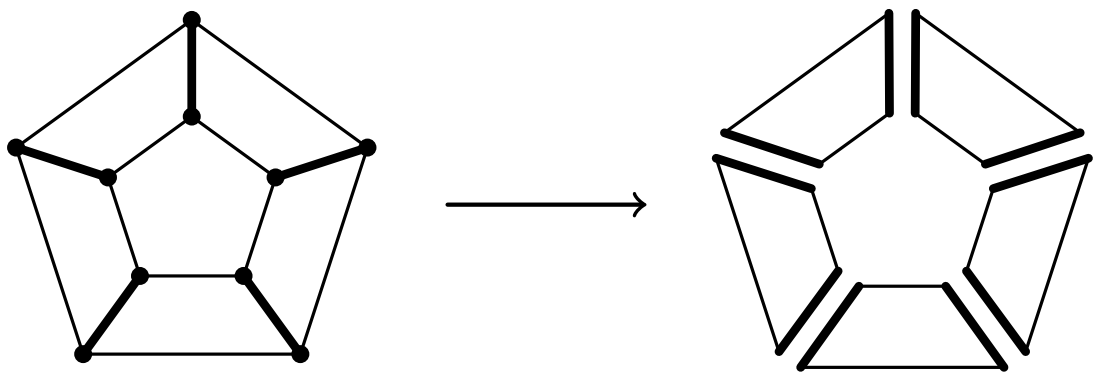

\Needspace{12\baselineskip}
\paragraph{Splitting unit edges.}
Give the rim edges of a prism value $1/2$ and its rungs value one. Assign one copy of each rung to each adjacent square (Figure~\ref{fig:prism}). For rims of length at least five this gives a partition as in Theorem~\ref{thm:main} even though Corollary~\ref{cor:short} does not apply. The cycle-cut result of Jin, Klein and Williamson~\cite{jkw} already covers these prisms. For even rim length the point is the midpoint of two Hamiltonian cycles (Section~\ref{sec:cyclecuts}). Section~\ref{sec:cubic} gives unique LP optima requiring splitting for every $n\ge18$. Neither cycle cuts nor the two sparsity bounds apply. Only the first case falls within the enumeration of Cook, Hougardy and Petrich~\cite[Table~4]{chp}.

Theorem~\ref{thm:main} takes the partition as input. After proving the theorem in Sections~\ref{sec:pairing}--\ref{sec:lift}, we establish sharpness in Section~\ref{sec:donuts}. Section~\ref{sec:scope} asks how to find a partition and when subdividing a unit edge rules one out. Sections~\ref{sec:squares} and~\ref{sec:coverage} compare the hypotheses on square points and regular supports.

\section{Pairing the four incidences}
\label{sec:pairing}
Normalize the partition in Theorem~\ref{thm:main} in linear time by splitting each nonsimple four-edge trail into two digons. The next lemma allows trails of any length.

Pair the four incidences at each vertex of $G$. Together these pairings form a \emph{transition system}. Following the pairs partitions the edge copies into closed trails. Conversely, a trail partition pairs the entering and leaving incidences at each visit to a vertex.

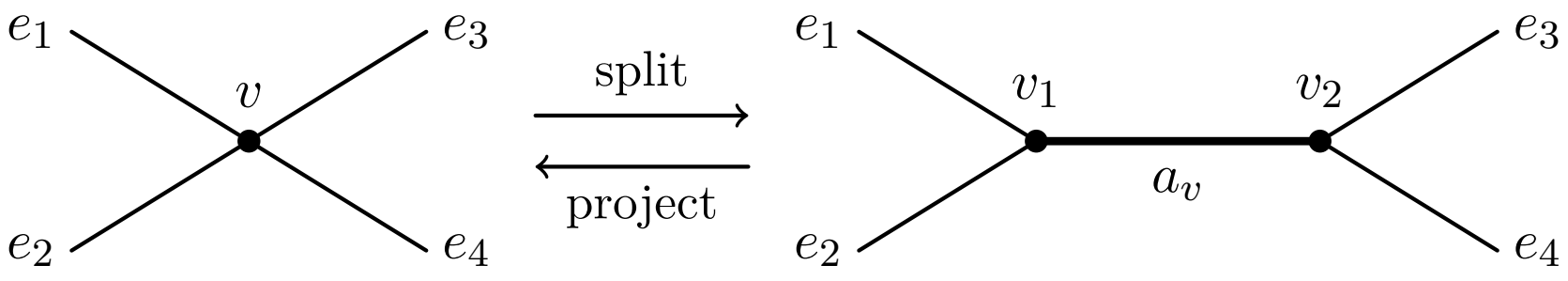
\begin{figure}[!htb]
\centering
\begin{tikzpicture}[line cap=round,edgecopy/.style={line width=.8pt},
  artificial/.style={line width=1.65pt}]
\coordinate (v) at (0,0);
\coordinate (p) at (5.55,0);
\coordinate (q) at (7.55,0);
\foreach \u/\x/\y/\i/\side in {v/-1.25/.77/1/left,v/-1.25/-.77/2/left,
 v/1.25/.77/3/right,v/1.25/-.77/4/right,
 p/-1.25/.77/1/left,p/-1.25/-.77/2/left,q/1.25/.77/3/right,q/1.25/-.77/4/right}{
 \draw[edgecopy] (\u) -- ++(\x,\y) node[\side,inner sep=2.8pt] {$e_{\i}$};
}
\draw[artificial] (p)--node[below=1pt] {$a_v$}(q);
\foreach \u/\l in {v/v,p/v_1,q/v_2}{\fill (\u) circle(2.3pt) node[above=3pt] {$\l$};}
\draw[->,thick] (2.02,.18)--node[above]{\small split}(3.52,.18);
\draw[<-,thick] (2.02,-.18)--node[below]{\small project}(3.52,-.18);
\end{tikzpicture}
\caption{The pairs $\{e_1,e_2\}$ and $\{e_3,e_4\}$ determine the two corners of $v$. The thick edge $a_v$ has value one and cost zero. Projection identifies the corners and discards the resulting loop.}
\label{fig:split}
\end{figure}

Fix any transition system. Split each $v\in V$ into two \emph{corners} $v_1,v_2$, one for each pair, and join them by an artificial edge $a_v$ (Figure~\ref{fig:split}). Each original edge copy of $G$, called an \emph{old copy}, now joins the corners assigned to its incidences. Boyd and Carr~\cite[proof of Theorem~10, Case~2]{bc} split vertices shared by two triangles. Gupta et~al.~\cite[Appendix~B, arXiv version]{gupta} use a related split at a single vertex.

\Needspace{8\baselineskip}
An Euler circuit of $G$ gives a half-integral Carr--Vempala point~\cite{cv,bs}. The old copies form a Hamiltonian cycle on the corners and the artificial edges a perfect matching. By the argument of Lemmas~\ref{lem:pairing}--\ref{lem:projection}, any tour distribution with means $\rho/2$ on this cycle and $\rho$ on the matching projects to one with mean $\rho x$. This recovers the reduction of Boyd and Seb\H{o}~\cite[Theorem~9]{bs}. Haddadan and Newman~\cite[ESA version, Definition~3]{hn} allow a $2$-factor of half-edges. We need the freedom to prescribe \emph{every} pair, even if this creates digons.

Given costs $w$ on $K_V$, each old copy of $e$ gets value $1/2$ and cost $w_e$. Artificial edges get value one and cost zero. Keep copies distinct for tracing trails. For the LP on the $2n$ corners, define $\widehat x,\widehat w$ by summing parallel values and retaining their common cost. Only copies of the same edge can be parallel, so their total value is at most one. Unused pairs get value and cost zero.

\Needspace{18\baselineskip}
\begin{lemma}[Free pairing]\label{lem:pairing}
For every transition system, $\widehat x$ is feasible for the subtour LP on the $2n$ corners and $\widehat w\cdot\widehat x=w\cdot x$.
\end{lemma}
\begin{proof}
Each corner has two old incidences and one artificial edge, giving degree $1/2+1/2+1=2$. Consider a nonempty proper set $S$ of corners. Say that $S$ splits $v$ if it contains exactly one of $v_1,v_2$. If $S$ splits no vertex, its cut has the same capacity as the corresponding cut of $x$. If it splits at least two vertices, the crossing artificial edges alone give capacity at least two.

It remains to consider a cut splitting just one vertex $v$, with $v_1\in S$ and $v_2\notin S$. The old copies form a $2$-factor, so an even number cross the cut. We claim that at least two cross.

Suppose instead that no old copy crosses. Let $A$ consist of the vertices of $G$ with both corners in $S$, and let $C$ consist of those with both corners outside $S$. Both old copies at $v_1$ end at corners of $A$, since $G$ is loopless and only $v$ is split. Thus $A\ne\varnothing$ and $v\notin A$. No old copy joins $A$ to $v_2$ or to $C$, since it would cross the cut. The only copies leaving $A$ in $G$ are therefore the two assigned to $v_1$. This gives $|\delta_G(A)|=2$, contradicting the four-edge-connectivity of $G$.

The crossing artificial edge $a_v$ and at least two old copies give capacity at least $1+2(1/2)=2$. Finally, the artificial edges cost zero, so
\[
  \widehat w\cdot\widehat x
    =\sum_{e\in E(K_V)}(2x_e)\,\tfrac12 w_e=w\cdot x. \qedhere
\]
\end{proof}

\paragraph{Restoring unit paths.}
From now on, fix the transition system induced by the normalized short-trail partition. Each visit uses its own corner, so the old copies form vertex-disjoint digons, triangles and squares. Replace each digon by one unit edge at the common cost of its copies. This gives exactly the simple support of $\widehat x$, since two parallel old copies exhaust both old incidences at each end. Call the remaining triangles and squares \emph{sites}.

Each site corner has just its artificial unit edge. A digon corner also has the replacement unit. Thus units form paths between site corners or cycles. A cycle would be a whole component, so by Lemma~\ref{lem:pairing} it can occur only as the entire split support. A path can be a single artificial edge.

To \emph{project} a tour, identify $v_1$ and $v_2$ for each $v$, delete the resulting loops and add the multiplicities of edges with the same endpoints.

\begin{lemma}[Projection]\label{lem:projection}
A tour $\widehat m$ on the split support projects to a tour $m$ on the original support with $w\cdot m=\widehat w\cdot\widehat m$. If split tours have mean multiplicity $4/3$ on unit edges and $2/3$ on site edges, their projections have mean $4x/3$.
\end{lemma}
\begin{proof}
Identifying corners and deleting loops leaves a connected multigraph spanning $V$. The degree at $v$ is the sum of the two corner degrees minus $2\widehat m_{a_v}$, hence even. Only artificial edges become loops. They cost zero, and every surviving edge retains its original cost.

Fix an original edge $e$. If its copies form a digon, then $x_e=1$ and its replacement has mean multiplicity $4/3$. Otherwise all $2x_e$ copies are site edges. Their multiplicities add under projection, giving mean $(2x_e)(2/3)=4x_e/3$ even when the copies lie on different sites.
\end{proof}

If there are only digons, use the single unit cycle once with probability $2/3$ and twice with probability $1/3$. This gives mean $4/3$ on every unit edge. For the cost bound, taking the cycle once costs $w\cdot x$ by Lemmas~\ref{lem:pairing} and~\ref{lem:projection}.

When there are sites, Lemma~\ref{lem:lift} supplies the means in Lemma~\ref{lem:projection} by assigning multiplicities to unit paths and site edges. The split costs need not be metric. We shortcut only after projection.

\Needspace{16\baselineskip}
\section{A search and a cubic graph}
\label{sec:search}
Assume there is at least one site. We use the split support twice. First we build a graph in which a search orders the visits to each square. The search needs only connectivity, but preserving bridgelessness lets us smooth one square after another. We then use the complementary pairing to build a cubic graph $B$ whose perfect matchings determine the doubled paths. Its bridgelessness follows directly from Lemma~\ref{lem:pairing}, independently of the search.

Shrink each site to a vertex and replace each unit path by an edge subdivided by a degree-two \emph{marker}. A \emph{port} is the end of a unit path at a site. Each site corner carries one port, so we use the same letter $p$ for both. Write $M(p)$ for the marker on its path. Markers distinguish parallel paths and let us treat a path returning to the same site as two ports with a common marker.

The graph is connected. A bridge would give a cut across a single unit edge of the split support, contradicting Lemma~\ref{lem:pairing}. Thus a triangle has three distinct markers. If two ports shared a marker, the third edge would be the only way out of the triangle and its returning path, hence a bridge.

To \emph{smooth} a square vertex, delete it and pair the four loose ends, or \emph{stubs}, left at its markers. Each pair gives a new edge, called a \emph{link}, between its markers. At a square we will use one of the two pairings of cyclically adjacent ports.

We use the degree-four case of Fleischner's splitting lemma~\cite{fleischner}, suppressing the two vertices created by the split. We give a direct proof for multigraphs that includes the cut-vertex case.

\begin{lemma}[Smoothing]\label{lem:smoothing}
Let $q$ be a degree-four vertex of a connected bridgeless multigraph $H$, with all four edges at $q$ leading to degree-two markers. Of the three pairings of its stubs, at most one fails to preserve connectivity and bridgelessness. Every successful pairing gives two loopless links.
\end{lemma}
\begin{proof}
Every component of $H-q$ contains at least two stubs, since a component with just one would give a bridge in $H$. Count stubs separately even when they lie at the same marker.

If $H-q$ has two components, each has two stubs. Two of the three pairings join the components twice. Either puts both new links on a cycle. Any bridge within a component separates its two stubs, since otherwise it would have been a bridge in $H$. The two links and a path through the other component give a detour around that bridge.

\Needspace{7\baselineskip}
Now suppose $H-q$ is connected. Each bridge separates the four stubs into two nonempty sets, again because $H$ has no bridge. Every pairing crosses a $1+3$ split because the lone stub must be paired across it. All $2+2$ splits give the same unordered bipartition. To see this, delete all bridges and contract each remaining component to a vertex, then restore the bridges to form the \emph{bridge tree}. Root the tree anywhere. The sets of stubs below two tree edges are nested or disjoint. Two such sets of size two are therefore identical or complementary.

Thus at most one pairing misses any $2+2$ split. Crossing every split gives a detour around every bridge, and each new link has its endpoints connected in $H-q$.

The four stubs lie at two or more markers. A loop would use both incidences of its marker and isolate it from the others, contradicting connectivity.
\end{proof}

At least one adjacent pairing succeeds. As markers keep degree two, Lemma~\ref{lem:smoothing} applies again even in the presence of earlier links. Smooth all squares, recording the two links from each.

\subsection{Ordering the visits}
The search orders the links before we choose a matching. Mark any one marker as reached. Repeatedly choose an unprocessed triangle or link incident to a reached marker. For a triangle, mark all three of its markers as reached. For a link, traverse it from a reached endpoint and mark the other as reached. If both are reached, choose either direction. Stop when no step is possible.

\begin{figure}[!htb]
\centering
\begin{tikzpicture}[line cap=round,scale=.85]
\foreach \x/\k in {0/0,5.4/1,10.8/2}{
\begin{scope}[xshift=\x cm]
\coordinate(a) at (0,1.65);\coordinate(b) at (2.4,1.65);\coordinate(c) at (2.4,0);\coordinate(d) at (0,0);
\ifnum\k=0 \draw[thick](a)--(b)--(c)--(d)--cycle;\node at(1.2,-.64){\small cyclic order};\fi
\ifnum\k=1 \draw[line width=1pt](a)--node[below=1pt] {$L_{ab}$}(b);
\draw[line width=1pt,->,>=stealth,shorten >=3pt](c)--node[above=1pt] {$L_{cd}$}(d);
\node at(1.2,-.64){\small search links};\fi
\ifnum\k=2 \draw[line width=1pt](a)--(.48,.825)--(d) (b)--(1.92,.825)--(c);
\draw[line width=1pt](.48,.825)--(1.92,.825);
\fill (.48,.825)circle(2.6pt) (1.92,.825)circle(2.6pt);
\node at(1.2,-.64){\small matching graph};\fi
\foreach \p/\pos in {a/left,b/right,c/right,d/left}{
  \ifnum\k=1 \draw[fill=white,thick](\p)circle(2.55pt);
  \else\fill(\p)circle(2pt);\fi
  \node[\pos] at(\p){$\p$};
}
\end{scope}}
\end{tikzpicture}
\caption{The search pairs the rows, and the matching graph groups the columns. In the middle, each hollow circle labeled $p$ denotes the marker $M(p)$. Either direction is allowed on $L_{ab}$. The direction of $L_{cd}$ fixes the labels. On the right the horizontal edge is internal to $B$.}
\label{fig:links}
\end{figure}
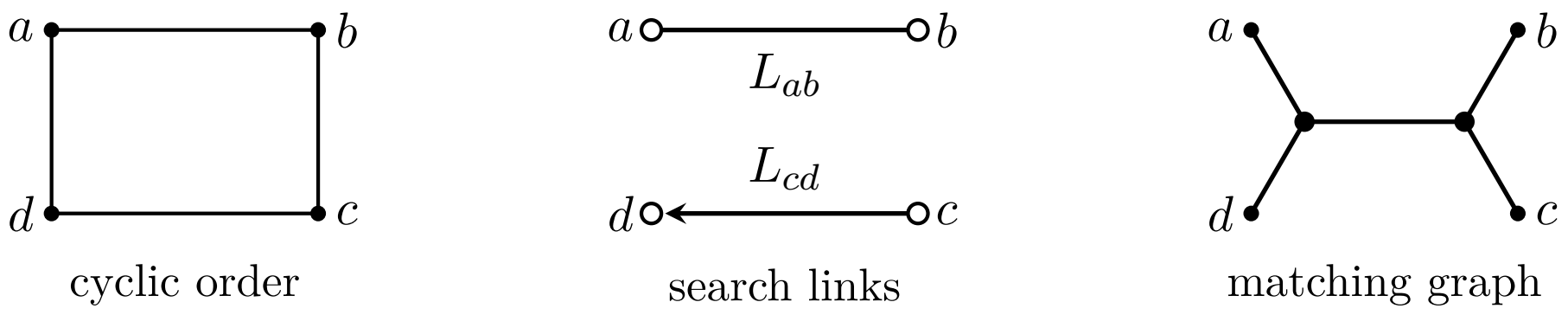

\Needspace{10\baselineskip}
Each square has two visits, one per link (Figure~\ref{fig:links}). Name the ports of the second link $c,d$ in traversal order. Of the two ports on the first link, label the one adjacent to $d$ by $a$ and the one adjacent to $c$ by $b$. Thus $a,b,c,d$ occur in cyclic order around the square. Write $L_{pq}$ for the search link between $M(p)$ and $M(q)$ and $pq$ for the square edge between the ports.

The last claim below rules out multiplicity four in Proposition~\ref{prop:projected}.

\begin{lemma}[Search order]\label{lem:searchorder}
The search reaches every marker and processes each triangle and link exactly once. Each link is traversed from a reached marker. At every square, $L_{ab}$ comes first, in either direction, and $L_{cd}$ runs from $M(c)$ to $M(d)$. Before this second visit, $M(a),M(b)$ and $M(c)$ have all been reached. No marker is the tail of two second links.
\end{lemma}
\begin{proof}
If a marker remains unreached, a path to it from the start contains an available link or triangle crossing from reached to unreached. Once all markers are reached, every remaining step is available. The labeling rule gives the asserted order and directions.

A marker other than the start is first reached through a triangle or as the head of a link. Hence its two incidences cannot both be outgoing second links. At the starting marker the first step uses a triangle or a first link.
\end{proof}

\subsection{The matching graph}
Return to the sites before smoothing. In the orientation of Figure~\ref{fig:links}, the search paired ports in the same row. Turn the pairing by a quarter turn. Give $B$ one vertex per triangle. For a square, give $B$ one vertex for the column $\{a,d\}$ and one for $\{b,c\}$. Join the two column vertices by an \emph{internal} edge. Each unit path gives an \emph{external} edge between the vertices carrying its ports.

Each triangle vertex has three ports, and each column vertex has two ports and an internal edge. Thus $B$ is cubic. Contracting its internal edges recovers the connected graph of sites and unit paths with the markers suppressed, so $B$ is connected.

A bridge in $B$ would give a cut of capacity one in the split support. For an external bridge, expand each site on its own shore. Every unit path except the one represented by the bridge has both ends on the same shore and can be restored there. Cut the exceptional path at any one unit edge. This is the only crossing edge.

For an internal bridge, put $a,d$ on one side and $b,c$ on the other. Expand all other sites intact. Each unit path has both ends on the same side, so it can be restored there. Only $ab$ and $cd$ cross, of total capacity $1/2+1/2=1<2$. Both cases contradict the lower bound of two in Lemma~\ref{lem:pairing}. Thus $B$ is bridgeless for any choices of the adjacent pairings. A loop at a cubic vertex would force its remaining edge to be a bridge, so $B$ is loopless as well.

Every cut of $B$ with an odd number of vertices on one side has odd size by cubicity, hence size at least three. The vector with every entry $1/3$ therefore has degree one at every vertex and value at least one on every odd cut. By Edmonds' perfect matching polytope theorem~\cite{edmonds}, it is a convex combination of perfect matchings. Draw $N$ from any such distribution.

\Needspace{10\baselineskip}
\section{The affine lift}
\label{sec:lift}
Fix the search and the labels of Section~\ref{sec:search}. We make each edge multiplicity affine in the matching indicators. The edge marginals alone then determine the means, without any independence assumption. Minimizing the cost of a lifted tour reduces to one minimum-weight perfect matching (Section~\ref{sec:one-matching}).

\subsection{A tour for every matching}
For a perfect matching $N$ of $B$, let $D_p$ indicate whether the external edge for the unit path at port $p$ belongs to $N$. Write $D=(D_p)_p$. The two ends of a path have the same indicator.

\begin{lemma}[Lift]\label{lem:lift}
There is an affine map $D\mapsto\widehat m$ assigning to each perfect matching $N$ of $B$ the multiplicities of a tour on the split support. If each edge of $B$ belongs to $N$ with probability $1/3$, the mean multiplicities are $4/3$ on unit edges and $2/3$ on site edges.
\end{lemma}
\begin{proof}
Use each edge of the unit path at $p$ with multiplicity $1+D_p$. Every interior vertex of the path then has degree two or four.

\emph{Triangles.} Exactly one port has a doubled path. Omit the edge opposite this port and use the other two once. Thus $\widehat m_{ij}=1-D_k$ for the third corner $k$. The three corners are connected, with degree four at the doubled port and two at the others.

\emph{Squares.} The first visit must connect $a$ to $b$ in every matching. On the second it suffices to join $d$ to $c$ or $a$, since both are already reached. The \emph{state} is the set of ports $p$ with $D_p=1$. Choosing the internal edge gives the empty state. Otherwise the matching selects one port from each column. Thus $D_a+D_d=D_b+D_c\in\{0,1\}$, giving the five patterns of Figure~\ref{fig:states}.

\Needspace{8\baselineskip}
Start with $ab$ and $cd$. If $D_a=1$, replace $cd$ by $da$. If $D_d=1$, replace $ab$ by $da$. Since $a$ and $d$ share a column, at most one replacement occurs. At $b$, doubling the path and removing $ab$ each change the parity of the degree. Add one copy of $bc$ for each change. When both occur, zero copies would also restore parity, but then neither side at $b$ would be available to connect it to $a$ on the first visit. Thus
\[
 \begin{array}{ll}
 \widehat m_{ab}=1-D_d,& \widehat m_{bc}=D_b+D_d,\\[3pt]
 \widehat m_{cd}=1-D_a,& \widehat m_{da}=D_a+D_d .
 \end{array}
\]

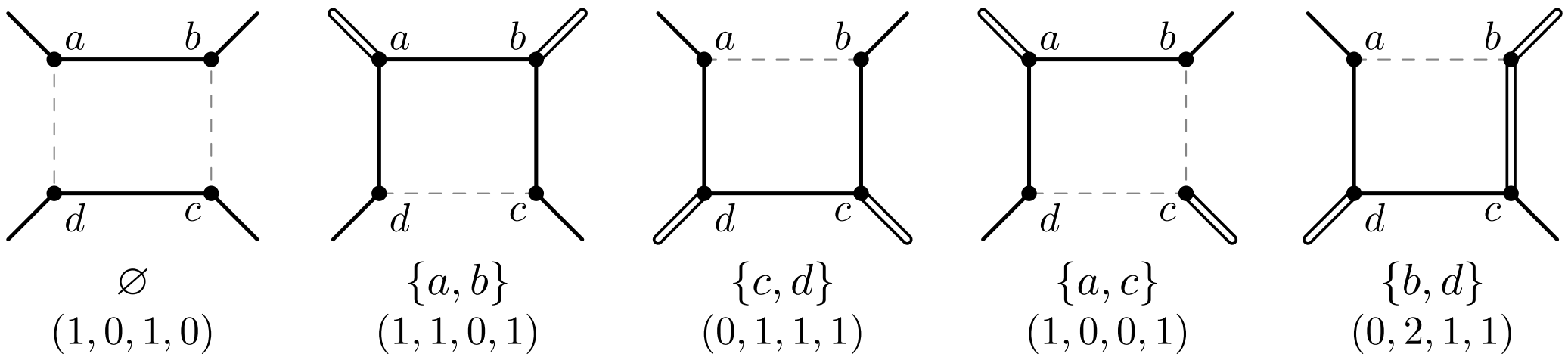
\begin{figure}[!htb]
\centering
\begin{tikzpicture}[line cap=round,line join=round,scale=.96,
    once/.style={line width=.95pt},
    twice/.style={line width=.7pt,double,double distance=1.3pt}]
\foreach \j/\ports/\ma/\mb/\mc/\md/\pa/\pb/\pc/\pd in {
  0/{\varnothing}/1/0/1/0/once/once/once/once,
  1/{\{a,b\}}/1/1/0/1/twice/twice/once/once,
  2/{\{c,d\}}/0/1/1/1/once/once/twice/twice,
  3/{\{a,c\}}/1/0/0/1/twice/once/twice/once,
  4/{\{b,d\}}/0/2/1/1/once/twice/once/twice}{
\begin{scope}[xshift=\j*2.96cm]
\coordinate(a) at (0,1.22);\coordinate(b) at (1.43,1.22);\coordinate(c) at (1.43,0);\coordinate(d) at (0,0);
\draw[black!48,dashed] (a)--(b)--(c)--(d)--cycle;
\ifnum\ma=1 \draw[once](a)--(b);\fi
\ifnum\mb=1 \draw[once](b)--(c);\fi
\ifnum\mb=2 \draw[twice](b)--(c);\fi
\ifnum\mc=1 \draw[once](c)--(d);\fi
\ifnum\md=1 \draw[once](d)--(a);\fi
\draw[\pa](a)--++(-.42,.42);
\draw[\pb](b)--++(.42,.42);
\draw[\pc](c)--++(.42,-.42);
\draw[\pd](d)--++(-.42,-.42);
\foreach \p/\pos in {a/above right,b/above left,c/below left,d/below right}{
\fill(\p) circle (2pt);\node[\pos,inner sep=2.3pt]at(\p){\small$\p$};}
\node at (.715,-.82) {$\ports$};
\node at (.715,-1.28) {\small$(\ma,\mb,\mc,\md)$};
\end{scope}}
\end{tikzpicture}
\caption{The five square states. Outward lines show unit paths. Dashed, single and double strokes indicate zero, one and two copies. The tuples give multiplicities in the order $ab,bc,cd,da$.}
\label{fig:states}
\end{figure}
Adding the path incidences gives degrees $2+2D_a$ at $a$, $2+2D_b$ at $b$ and $2+2D_d$ at both $c$ and $d$. At $c$ the matching constraint gives
\[
 \begin{aligned}
 \deg(c)&=(1+D_c)+(D_b+D_d)+(1-D_a)\\
        &=2+(D_b+D_c)+D_d-D_a\\
        &=2+(D_a+D_d)+D_d-D_a=2+2D_d .
 \end{aligned}
\]

A unit path returning to the same square must join opposite corners. Joining $a$ to $b$ or $c$ to $d$ would make $L_{ab}$ or $L_{cd}$ a loop, contrary to Lemma~\ref{lem:smoothing}. Joining $a$ to $d$ or $b$ to $c$ would give a loop in $B$. Thus the only possible coincidences are $M(a)=M(c)$ and $M(b)=M(d)$. Use the same indicator at both ends of a returning path. For example, if $M(b)=M(d)$ then $\widehat m_{bc}=2D_b$. The formulas count each incidence at its own corner.

\Needspace{10\baselineskip}
\emph{Connectivity.} Contract the unit paths in the lift to their markers and follow the search of Lemma~\ref{lem:searchorder}. Our invariant is that \emph{all reached markers lie in the component of the starting marker}. This holds initially. Each step extends the component using only edges of the current site. A triangle connects its three markers. On the first visit $L_{ab}$ we use $ab$ if $D_d=0$. If $D_d=1$ then $D_a=0$, so $cd$ survives and both $da$ and $bc$ are present. The detour $a,d,c,b$ works in either direction.

Only the second visit uses the order of the links. Before $L_{cd}$, Lemma~\ref{lem:searchorder} ensures that $M(a),M(b)$ and $M(c)$ have all been reached. It suffices to attach $M(d)$ to any of them. If $D_a=0$, the edge $cd$ attaches it to $M(c)$. If $D_a=1$, the edge $da$ attaches it to $M(a)$.

This explains why $D_c$ need not appear in the formulas. In state $\{a,c\}$ both $bc$ and $cd$ have multiplicity zero. Corner $c$ has degree two and connects to the rest of the tour only by its doubled unit path. Its marker $M(c)$ is already in the starting component, so attaching $d$ through $a$ suffices.

The search reaches every marker. Every vertex lies on a unit path, and every path is used at least once. Expanding the paths gives a connected spanning multigraph with even degrees.

\emph{Means.} All formulas are affine. Under the stated marginals, $\EE[D_p]=1/3$, so each unit edge has mean $1+1/3=4/3$. Each site edge has mean $1-1/3=2/3$ or $1/3+1/3=2/3$, even when the two indicators coincide.
\end{proof}

\begin{proof}[Proof of Theorem~\ref{thm:main}, distributional assertion]
If there are only digons, use Section~\ref{sec:pairing}. Otherwise draw $N$ as in Section~\ref{sec:search} and lift by Lemma~\ref{lem:lift}. Lemma~\ref{lem:projection} gives mean $4x/3$ after projection.
\end{proof}

\begin{figure}[!htb]
\centering
\begin{tikzpicture}[line cap=round,font=\small,
  unit/.style={line width=1.65pt},two/.style={double,double distance=1.4pt,thick}]
\foreach \x/\j in {0/0,3.7/1,7.4/2,11.1/3}{
\begin{scope}[xshift=\x cm]
\coordinate (a) at (0,1.65);\coordinate (b) at (1.9,1.65);
\coordinate (c) at (1.9,0);\coordinate (d) at (0,0);
\ifnum\j=0
  \draw[semithick] (a)--(b)--(c)--(d)--cycle;
  \draw[unit] (a)--(c);\draw[unit,preaction={draw=white,line width=4.6pt}](b)--(d);
  \node at (.95,-.68) {point $x$};
\fi
\ifnum\j=1
  \draw[->,>=stealth,thick,shorten >=2.5pt] (0,.825) to[bend left=52] node[above] {$L_{ab}$}(1.9,.825);
  \draw[->,>=stealth,thick,shorten >=2.5pt] (0,.825) to[bend right=52] node[below] {$L_{cd}$}(1.9,.825);
  \node at (.95,-.68) {search};
\fi
\ifnum\j=2
  \draw[unit] (0,.825) to[bend left=56] node[above] {$ac$}(1.9,.825);
  \draw[semithick] (0,.825)--(1.9,.825);
  \draw[semithick] (0,.825) to[bend right=56] node[below] {$bd$}(1.9,.825);
  \node at (.95,-.68) {matching in $B$};
\fi
\ifnum\j=3
  \draw[thick] (b)--(a)--(d)--(b);
  \draw[two,preaction={draw=white,line width=5.4pt}](a)--(c);
  \node at (.95,-.68) {projected tour};
\fi
\ifnum\j=1
  \foreach \t/\v/\dir in {0/a/left,1.9/b/right} \draw[fill=white,thick](\t,.825)circle(2.45pt) node[\dir,inner sep=3pt,font=\scriptsize] {$M(\v)$};
\else\ifnum\j=2
  \foreach \t in {0,1.9} \fill(\t,.825)circle(2.3pt);
\else
  \foreach \p/\pos in {a/left,b/right,c/right,d/left}{\fill(\p)circle(1.9pt) node[\pos] {$\p$};}
\fi\fi
\end{scope}}
\end{tikzpicture}
\par\medskip
\begin{tikzpicture}[font=\small,line cap=round,line join=round,
    absent/.style={draw=black!45,densely dashed,line width=.55pt},
    used/.style={line width=.95pt},
    twice/.style={line width=.6pt,double,double distance=1.35pt},
    pathmarker/.style={circle,draw=black!70,fill=white,inner sep=1pt,minimum size=4.2mm,font=\scriptsize},
    visitlink/.style={->,>=stealth,line width=.9pt,shorten >=1pt}]
\foreach \x/\k in {0/0,9.5/1}{
  \begin{scope}[xshift=\x cm]
    \coordinate(a)at(0,2.05);\coordinate(b)at(3.35,2.05);
    \coordinate(c)at(3.35,0);\coordinate(d)at(0,0);
    \coordinate(A)at(.98,1.5);\coordinate(D)at(2.37,1.5);
    \coordinate(C)at(2.37,.55);\coordinate(B)at(.98,.55);
    \draw[absent](b)--(c)--(d) (D)--(C);
    \draw[used](d)--(a)--(b) (B)--(A)--(D) (b)--(D) (d)--(B);
    \draw[twice](a)--(A) (c)--(C);
    \ifnum\k=0 \draw[absent](B)--(C);
    \else \draw[twice](B)--(C);\fi
    \foreach \p/\pos/\v in {a/left/a,b/right/b,c/right/c,d/left/d}{
      \fill(\p)circle(1.8pt) node[\pos,inner sep=3pt] {$\v$};}
    \foreach \p/\pos/\v in {A/below right/a,D/below left/d,C/above left/c,B/above right/b}{
      \fill(\p)circle(1.8pt) node[\pos,inner sep=2pt,font=\scriptsize] {$\v'$};}
    \foreach \p/\n/\pos in {a/1/below right,b/2/below left,c/3/above left,d/4/above right}{
      \node[\pos,inner xsep=3.6pt,inner ysep=7pt,font=\scriptsize] at (\p) {$\n$};}
    \ifnum\k=0 \node at (1.675,-.52) {path $3$ isolated};
    \else \node at (1.675,-.52) {path $3$ connected};\fi
  \end{scope}}
\begin{scope}[xshift=5.15cm]
  \foreach \i/\x/\y in {1/0/1.9,2/2.55/1.9,3/2.55/.15,4/0/.15}
    \node[pathmarker](m\i) at (\x,\y) {$\i$};
  \draw[visitlink](m1)--node[below,font=\footnotesize]{outer}(m2);
  \draw[visitlink](m2)--node[right,font=\footnotesize]{inner}(m3);
  \draw[visitlink](m3)--node[above,font=\footnotesize]{outer}(m4);
  \draw[visitlink](m4)--node[left,font=\footnotesize]{inner}(m1);
  \node at (1.275,-.52) {search from $1$};
\end{scope}
\end{tikzpicture}
\caption{In the top row, matching $ac$ gives the projected tour on $K_4$. In the bottom row, vertex names stay fixed and paths $1$ and $3$ are doubled in both drawings. The search changes the roles of the inner corners.}
\label{fig:four}
\end{figure}
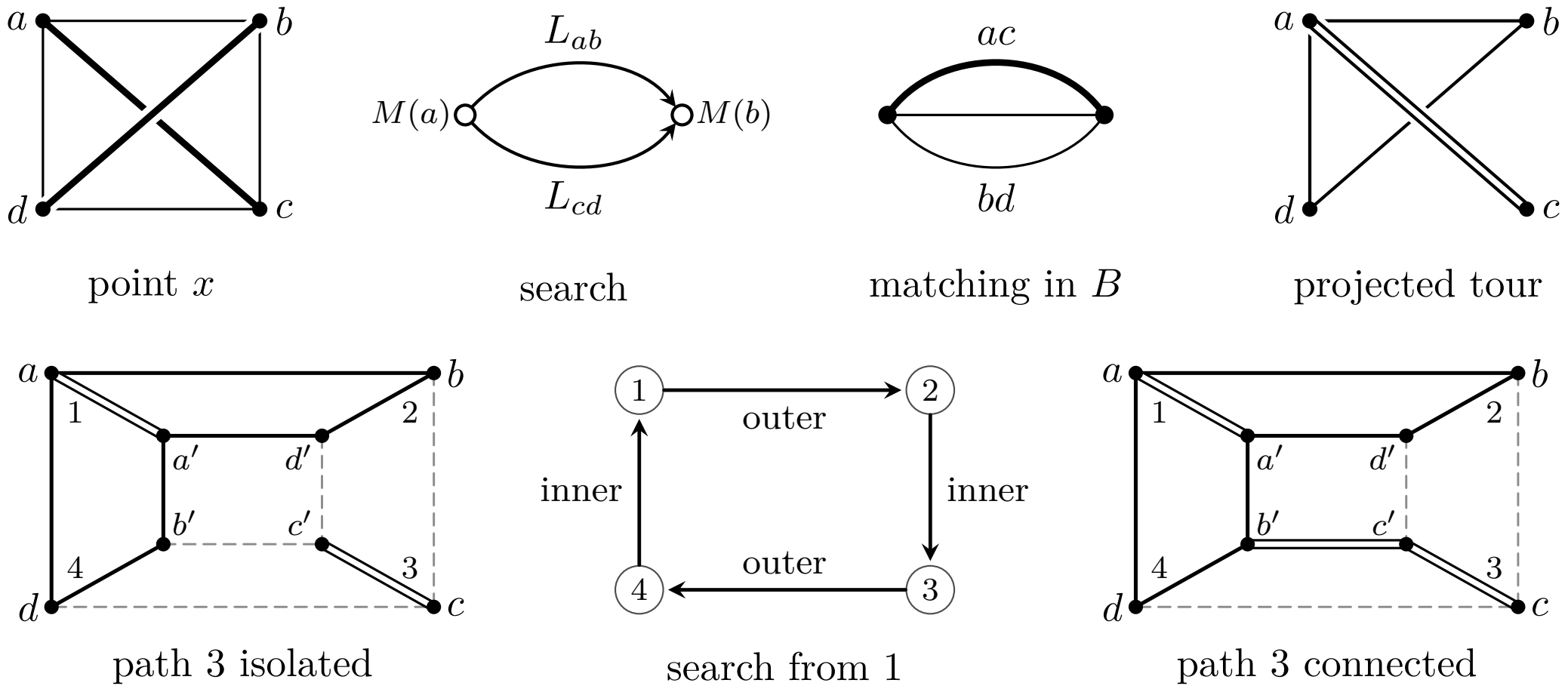

\paragraph{One square.}
On $K_4$ give each side of $abcd$ value $1/2$ and each diagonal value one (Figure~\ref{fig:four}, top). Each diagonal digon becomes a three-edge unit path. Traverse $L_{ab}$ and then $L_{cd}$, both from $M(a)=M(c)$ to $M(b)=M(d)$. The three parallel edges of $B$ give three matchings. Choosing the internal edge, $ac$ or $bd$ gives state $\varnothing$, $\{a,c\}$ or $\{b,d\}$, respectively. Their tuples in Figure~\ref{fig:states} sum to $(2,2,2,2)$, so uniform choice gives mean $2/3$ on the sides and $4/3$ on the diagonals.

\paragraph{Two squares.}
Join $abcd$ to $a'b'c'd'$ by unit rungs $aa',bd',cc',db'$, numbered $1,2,3,4$ in Figure~\ref{fig:four} (bottom). Use digons for the rungs and smooth along $ab,cd$ and $a'b',c'd'$. Match paths $1$ and $3$. Using the printed names as roles gives state $\{a,c\}$ on both squares. Neither $c$ nor $c'$ retains a square edge, isolating path $3$. Its marker would start two second visits, contrary to Lemma~\ref{lem:searchorder}.

Instead follow $1\to2\to3\to4\to1$, alternating outer and inner links. We reach $3$ on the first inner visit. The last link $4\to1$ assigns the inner roles $(a,b,c,d)$ to $(d',c',b',a')$. The columns and matching are unchanged. The inner state is now $\{b,d\}$, so $c'b'$ joins paths $3$ and $4$ with two copies.

\Needspace{15\baselineskip}
\paragraph{Edge usage after projection.}
Projection can add contributions from two sites. Lemma~\ref{lem:searchorder} limits their sum, and Section~\ref{sec:verification} gives examples attaining both extremes.

\begin{proposition}[Projected multiplicities]\label{prop:projected}
Before shortcutting, every original unit edge has multiplicity in $\{0,1,2,3\}$ in every tour of the construction, with mean $4/3$.
\end{proposition}
\begin{proof}
Fix a unit edge $e$. Theorem~\ref{thm:main} gives its mean. If its copies form a digon, the replacement edge has multiplicity one or two. Otherwise they belong to distinct sites since the normalized cycles are simple in $G$. Among site edges, only $bc$ in a square can have multiplicity two. Thus multiplicity four requires copies $b_1c_1,b_2c_2$ in two squares with $D_{b_i}=D_{d_i}=1$ and $D_{c_i}=0$ for $i=1,2$.

At each endpoint of $e$ the copies use different corners. Both are site corners, so the artificial edge joining them is a whole unit path and their indicators agree. Since corners labeled $b$ have indicator one and those labeled $c$ have indicator zero, one endpoint carries $b_1,b_2$ and the other $c_1,c_2$. The marker $M(c_1)=M(c_2)$ of the artificial unit path $c_1c_2$ is then the tail of both $L_{c_1d_1}$ and $L_{c_2d_2}$. This contradicts Lemma~\ref{lem:searchorder}.
\end{proof}

\Needspace{16\baselineskip}
\subsection{One minimum-weight perfect matching}
\label{sec:one-matching}

\begin{proof}[Proof of Theorem~\ref{thm:main}, algorithmic assertion]
If there are only digons, project the unit cycle of Section~\ref{sec:pairing} and shortcut it at cost at most $w\cdot x$. Now assume there is a site.

\emph{Matching weights.} Matching a path pays for one extra traversal and changes the site costs at its two ends. Expand each site's cost by Lemma~\ref{lem:lift}, treating its port indicators as separate variables. Let $\iota(p)$ be the coefficient of $D_p$. For the external edge $f$ of a path $P$ with ports $p,q$, set

\[
   w'(f)=\widehat w(P)+\iota(p)+\iota(q),
   \qquad \widehat w(P)=\sum_{e\in P}\widehat w_e .
\]
Both increments apply even if $P$ returns to the same square. Internal edges have weight zero.

At a triangle, $\iota(p)$ is minus the cost of the edge opposite $p$. The table gives the square coefficients.
\begin{center}
\setlength{\tabcolsep}{10pt}
\renewcommand{\arraystretch}{1.12}
\begin{tabular}{@{}lcccc@{}}
\toprule
Port $p$ & $a$ & $b$ & $c$ & $d$\\
\midrule
$\iota(p)$ & $\widehat w_{da}-\widehat w_{cd}$ & $\widehat w_{bc}$ & $0$ & $\widehat w_{da}+\widehat w_{bc}-\widehat w_{ab}$\\
\bottomrule
\end{tabular}
\end{center}
For example, doubling at $a$ replaces $cd$ by $da$, so $\iota(a)=\widehat w_{da}-\widehat w_{cd}$.

\emph{Cost identity.} Let $m(N)$ denote the projected multiplicities for a perfect matching $N$ of $B$. Each path contributes its cost once and a second time if its external edge is matched. Adding the site costs and using Lemma~\ref{lem:projection} gives
\[
 w\cdot m(N)=\sum_P \widehat w(P)+\sum_{\text{triangle edges }e}\widehat w_e
             +\sum_{\text{squares}}(\widehat w_{ab}+\widehat w_{cd})+w'(N).
\]
Only $w'(N)=\sum_{f\in N}w'(f)$ depends on $N$. The projected cost has mean $4w\cdot x/3$, so a minimum-weight perfect matching meets the bound without computing the distribution. Shortcut in the original metric. The exact edge means hold before shortcutting.

\emph{Running time.} Testing both smoothings at each square by depth-first search takes $O(n^2)$ time in total. The remaining steps outside matching take linear time on the support.

With $t$ triangles and $s$ squares, $3t+4s\le 2n$, so $B$ has $t+2s\le n$ vertices and at most $3n/2$ edges. For optimization we may retain a cheapest edge of each parallel class, recording its identity for the lift. Gabow's algorithm~\cite[Theorem~4.14]{gabow} takes $O(\nu(\mu+\nu\log \nu))$ time on $\nu$ vertices and $\mu$ edges. Thus the full algorithm uses $O(n^2\log n)$ arithmetic operations and comparisons. Reading a dense input takes a further $O(n^2)$ time.

\emph{Bit complexity.} Let $Q$ be the product of the denominators of the support costs. Its bit length is at most the sum of their bit lengths. Since each $w'(f)$ is an integer linear combination of these costs, we can maximize the integral weights $-Qw'(f)$ over perfect matchings. Put $W=\max_f |Qw'(f)|$. Gabow~\cite[Appendix~B, p.~39:66]{gabow} bounds the dual variables for weighted $b$-matching. For ordinary matching, take $b(v)=1$ at each vertex. The dual variables are then half-integral and bounded in magnitude by $(2|V(B)|+1)W$. Each edge slack involves one weight and $O(n)$ dual terms, so it too has polynomial bit length. This gives polynomial running time in the bit model.
\end{proof}

\Needspace{6\baselineskip}
\section{Sharpness on \texorpdfstring{$k$}{k}-donuts}
\label{sec:donuts}
Boyd and Seb\H{o}~\cite[pp.~11--12 of the arXiv version]{bs} give the Hamiltonian optimum. A feasible square point suffices to bound the ratio from below. For Corollary~\ref{cor:squares} we also certify its LP optimality. The $k$-donuts satisfy the cycle-cut condition~\cite{jkw}.

Arrange $k\ge2$ disjoint squares cyclically. Each has an inner and an outer \emph{rail} of cost $k$, joined at their two ends by \emph{rungs} of cost one. In each gap, join the right end of one square to the left end of its successor by two paths of $k$ edges each, inner to inner and outer to outer. All internal vertices are new and distinct. Each path edge costs one. Let $w$ be the shortest-path metric, and let $x$ assign $1/2$ to square edges, one to path edges and zero elsewhere.

\begin{proposition}[$k$-donuts]\label{prop:donuts}
For every $k\ge2$, the $k$-donut has $n=2k^2+2k$ vertices and $x$ is an optimal square point. The subtour LP value and minimum Hamiltonian cycle cost are
\[
   \mathrm{LP}(w)=3k^2+k,\qquad \mathrm{OPT}(w)=4k^2-2k+2 .
\]
\end{proposition}
\begin{figure}[!htb]
\centering
\begin{tikzpicture}[scale=.98,line cap=round,font=\small]
\fill[black!8,rounded corners=3pt] (2.68,-.32) rectangle (8.52,1.87);
\foreach \z in {0,8.2}{
\begin{scope}[xshift=\z cm]
\draw[line width=.9pt](0,0) rectangle (3,1.55);
\foreach \x in {0,3} \foreach \y in {0,1.55} \fill(\x,\y) circle(2.1pt);
\end{scope}}
\foreach \y in {0,1.55}{
\draw[line width=1.65pt] (3,\y)--(8.2,\y);
\foreach \x in {4.3,5.6,6.9} \fill(\x,\y) circle (2.1pt);
\draw[dotted,thick] (-.75,\y)--(0,\y) (11.2,\y)--(11.95,\y);}
\node[left] at (-.78,1.55) {outer};
\node[left] at (-.78,0) {inner};
\draw[dashed,rounded corners=3pt] (2.68,-.32) rectangle (8.52,1.87);
\node[above=2pt] at (1.5,1.55) {rail, cost $k$};
\node at (5.6,.77) {gap region};
\node[above=2pt] at (5.6,1.87) {path edges, cost $1$ each};
\node[align=center] (r) at (9.5,.77) {rung\\cost $1$};
\draw[->] (r.east)--(11.14,.77);
\end{tikzpicture}
\caption{One gap of the $4$-donut. The shaded region has four rails crossing its boundary, each with LP value $1/2$.}
\label{fig:gap}
\end{figure}
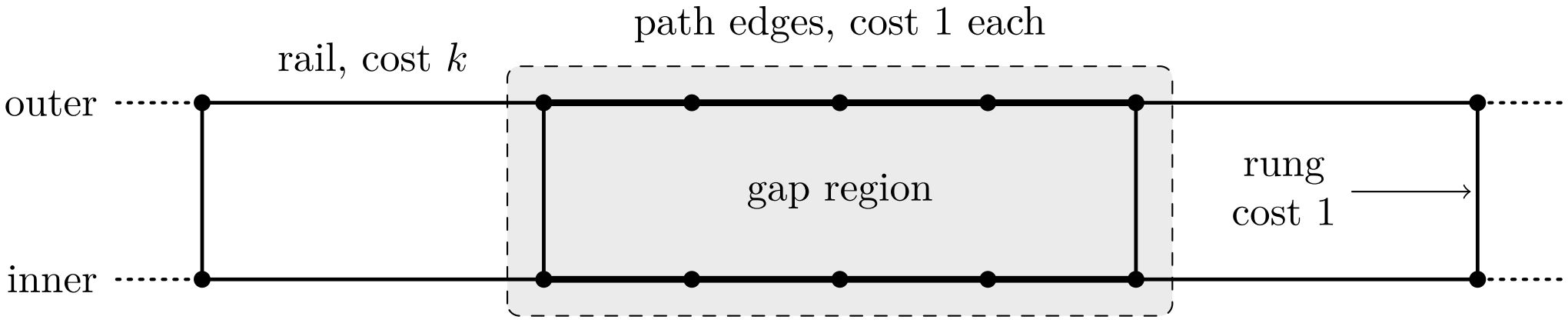

\begin{proof}
\emph{LP optimality.} There are $4k+2k(k-1)$ vertices, each of $x$-degree two. Each split square contributes at least one to a cut. If just one splits, a path edge must cross, since the remaining squares form a chain joining the four exposed ends. If none splits, contracting the squares gives a connected Eulerian graph, so every nontrivial cut crosses at least two path edges.

The $k$ \emph{gap regions} partition the vertices. Each consists of the two paths in a gap, including their endpoints (Figure~\ref{fig:gap}). Every metric edge costs at least one. An edge joining different regions costs at least $k$, since any support path between them uses a rail.

Let $F$ be the set of edges between regions. For any feasible point $y$, summing the $k$ region cut constraints counts each edge in $F$ twice, so $2y(F)\ge 2k$. This also holds for $k=2$, when the regions are complementary. The degree equations give total edge value $n$. Hence
\[
 w\cdot y\ \ge\ n+(k-1)y(F)\ \ge\ n+k(k-1)=3k^2+k .
\]
At $x$ every region cut crosses four half-valued rails. Each rail costs $k$ and every other support edge costs one, so both inequalities are tight.

\emph{Hamiltonian lower bound.} Expand each edge of a Hamiltonian cycle into a shortest support path. This gives a connected spanning Eulerian multigraph of the same cost. In each gap fix a transversal consisting of one edge from each path. Call each transversal and each pair of rails of a square a \emph{section}. Its \emph{load} is the sum of the two edge multiplicities. A section is \emph{missed} if its load is zero.

Deleting the sections breaks each gap path into two segments, each still attached to its end rung. This leaves $2k$ pieces, one per rung. Contracting these pieces gives a cycle with each edge doubled. Thus any two distinct sections together form a cut. Every such cut has positive even load, so all sections have the same load parity and at most one is missed.

Each internal vertex of a gap path has just two support neighbors. Its even degree forces equal parity on the two incident multiplicities, hence on the whole path. Two missing edges would isolate the vertices between them. Thus the path costs at least $k$ for odd multiplicities and at least $2(k-1)\ge k$ for even multiplicities.

If section loads are odd, each gap has one path of each parity, costing at least $3k-2$ together. Each rail pair costs at least $k$, giving a total of at least $k(3k-2)+k^2=4k^2-2k$.

If section loads are even, each gap costs at least $2k$ and at least $k-1$ rail pairs have load at least two. This gives the same bound $2k^2+2k(k-1)=4k^2-2k$.

Neither count includes rungs. The $2k$ rungs form the cut between the inner and outer cycles. Its load is positive and even, adding at least two to the cost.

\emph{Attainment.} The inner and outer cycles cost $4k^2$ together. Replace the two rails of any one square by its two rungs. This joins the cycles into a Hamiltonian cycle of cost $4k^2-2k+2$.
\end{proof}

It follows that $\mathrm{OPT}(w)/\mathrm{LP}(w)=(4k^2-2k+2)/(3k^2+k)\to4/3$.

\section{Scope of the hypothesis}
\label{sec:scope}
\subsection{Finding a partition}\label{sec:recognition}

In Corollaries~\ref{cor:short} and~\ref{cor:squares} we can read off a partition in $O(n)$ time. In general, normalization (Section~\ref{sec:pairing}) reduces recognition to exact cover of $E(G)$ by digons (on unit edges), triangles and simple squares. Each copy lies in $O(1)$ candidates by the degree bound. Listing them and checking a partition each take $O(n)$ time. Thus recognition is in NP. Trying the three pairings per vertex takes $O(n3^n)$ time.

\paragraph{A root multigraph.}
Take a loopless multigraph $F$ with degrees in $\{2,3,4\}$ and a cyclic order of the incident edges at each vertex. On vertex set $E(F)$, let each vertex of $F$ contribute a cycle through its incident edges in that order, using a digon at degree two. Keep all copies. These cycles partition the edges of a loopless multigraph $H$. Each edge of $F$ has two ends, so $H$ is four-regular.

Conversely, take the cycles of a normalized partition of $G$ as vertices of $F$. Each $v\in V(G)$ lies on two distinct cycles, using two incidences each. Join them by an edge named $v$. The cycles specify the orders, recovering $H=G$.

We have $H=2x$ for a half-integral subtour LP point $x$ exactly when $|E(F)|\ge3$ and $H$ is four-edge-connected. Indeed, the cut of $\{u,v\}$ then has size $8-2m_{uv}\ge4$, so the multiplicity $m_{uv}$ of each pair is at most two. Section~\ref{sec:regular} uses a simple root.

\paragraph{Without squares.}
A simple $G$ partitions into triangles exactly when it is the line graph of a simple cubic $F$. Parallel edges in $F$ would be adjacent twice in $G$. Find a connected simple root, if one exists, by Lehot's linear-time algorithm~\cite{lehot} and test cubicity. Whitney's theorem~\cite{whitney} gives uniqueness up to isomorphism since $G\ne K_3$.

For multigraphs we can also decide in linear time whether digons and triangles suffice. Ignore the identities of parallel copies. Try each of the at most three pairings of the neighbor multiset at a starting vertex. At $v$, a pair $(u,u)$ forces $(v,v)$ at $u$, while $(u,w)$ with $u\ne w$ forces $(v,w)$ at $u$ and $(v,u)$ at $w$. One forced pair fixes the remaining pair at that vertex. Propagate throughout the connected graph $G$. Reject a choice if a required adjacency is missing, a pair conflicts with an earlier one or the requests exceed the available multiplicity. Finally check that each proposed digon or triangle is requested equally often at all its vertices. This suffices since the requests use each adjacency with its available multiplicity, so copies can be assigned arbitrarily. Each vertex takes constant work.

With squares, a pair $(u,w)$ at $v$ no longer determines the pairs at $u$ and $w$. In $K_5$, either remaining vertex $z$ completes a square $uvwz$. In both cases the six unused edges form two triangles. We do not know whether recognition with squares is polynomial, even for simple four-regular, four-edge-connected graphs.

\subsection{Subdividing unit paths}
\label{sec:subdivision}
A \emph{half-cycle} is a cycle of half-edges, called a \emph{half-square} if it has length four. Suppose the half-edges form vertex-disjoint cycles. Vertices on them have one incident unit edge and all others have two. Unless the support is a unit cycle, the units form paths between half-cycle vertices.

\begin{lemma}[One unit path]\label{lem:unitpath}
Let $P$ be a unit path of length $\ell\ge2$ joining half-cycle vertices $a,b$. In a normalized short-trail partition, suppose some edge of $P$ does not form a digon with its copy. Then $\ell=2$, the ends are opposite corners of a half-square and the two copies of $P$ close along its two arcs.
\end{lemma}
\Needspace{8\baselineskip}
\begin{proof}
A simple cycle of length at least three using an edge of $P$ must follow all of $P$, since each internal vertex has only two neighbors. At each such vertex the two unused incidences lead to different neighbors and must be paired. Thus a second cycle uses the other copy of $P$.

The two edge-disjoint returns from $b$ to $a$ have length at most $4-\ell\le2$. Both start and end with half-edges, so consist entirely of half-edges. If $ab$ were a half-edge, the half-cycle through $ab$ would have a third vertex outside $P$. Yet only two half-edges would leave $V(P)$, giving a cut of capacity one. Thus both returns have length two, forcing $\ell=2$, and together form a half-square.
\end{proof}

\begin{corollary}\label{prop:subdivision}
If the half-edges form vertex-disjoint cycles and every maximal unit path has length at least two, a short-trail partition exists exactly when every half-cycle has length three or four.
\end{corollary}
\begin{proof}
By Lemma~\ref{lem:unitpath}, every half-edge on a partition cycle containing a unit edge belongs to a half-square. Each remaining half-cycle must itself be a partition cycle. The converse is Corollary~\ref{cor:short}, including the all-digon case.
\end{proof}

\paragraph{Prisms.}
Let the rims have length $r\ge5$ and the rungs be unit paths. A short simple cycle through a rim edge must traverse at least two rungs and use an edge of each rim. Thus each rim edge forces its side square, with one edge per rung. Every rung must be a single edge, and the partition in Figure~\ref{fig:prism} is unique up to exchanging parallel copies.

\subsection{Relation to cycle cuts}
\label{sec:cyclecuts}
A nonempty proper subset of $V$ is a \emph{tight shore} if its cut has capacity two in $x$, equivalently size four in $G$. Jin, Klein and Williamson~\cite[Definition~2]{jkw} require every nonsingleton tight shore, including the complement of a singleton, to be the union of two strictly smaller tight shores. They obtain a $4/3$ bound under this condition.

\Needspace{10\baselineskip}
\begin{lemma}[Tree certificate]\label{lem:tree}
Let a tree have leaf set $V$ and all internal vertices of degree three. If every edge splits the leaves into two tight shores, then $x$ satisfies the cycle-cut condition.
\end{lemma}
\begin{proof}
Fix a nonsingleton tight shore $S$ and root the tree at a leaf outside $S$. At the lowest common ancestor of the leaves in $S$, let $A,B$ be the leaf sets of the two child branches. Both are tight and meet $S$. By submodularity,
\[
 x(\delta(S\cap A))+x(\delta(S\cup A))\le x(\delta(S))+x(\delta(A))=4 .
\]
The intersection is nonempty and the union omits the root. Each term is at least two, so $S\cap A$ is tight. Likewise $S\cap B$ is tight. These two smaller shores partition $S$.
\end{proof}

\paragraph{Prisms with arbitrary rung lengths.}
For $r\ge3$, give the two rims value $1/2$ and every edge of each rung value one. This point is feasible. If both rims split, each contributes at least one. If just one splits, at least one rung crosses as well. Separating two intact rims cuts every rung, and putting both rims on one side forces two crossings on any rung meeting the other side.

To apply Lemma~\ref{lem:tree}, take a binary parenthesization of the rungs in rim order. Within each rung, group its vertices successively from one end. Suppress the degree-two root of the resulting binary tree. A complete rung includes both rim vertices. Leaf edges give singleton cuts. Each internal edge separates a proper interval of complete rungs or a proper initial segment of one rung. An interval cuts four half-edges. A proper initial segment cuts one unit edge and two half-edges. Both cuts are tight.

\begin{figure}[!htb]
\centering
\begin{tikzpicture}[line cap=round,line join=round,
  rung/.style={line width=1.65pt}]
  \begin{scope}[yshift=1.25cm]
    \foreach \i in {0,...,4}{
      \pgfmathtruncatemacro{\j}{mod(\i+1,5)}
      \draw[line width=.6pt] (90+72*\i:1.64)--(90+72*\j:1.64)
                   (90+72*\i:.72)--(90+72*\j:.72);
      \draw[rung] (90+72*\i:1.64)--(90+72*\i:.72);
      \foreach \r in {.72,1.18,1.64}
        \fill (90+72*\i:\r) circle (1.9pt);
      \node[font=\small] at (90+72*\i:1.96) {$\i$};
    }
  \end{scope}
  \begin{scope}[xshift=3.75cm,thick]
    \draw (1.1,2.87)--(7.7,2.87);
    \foreach \i in {0,...,4}{
      \pgfmathsetmacro{\topx}{\i<2 ? 1.1 : (\i>2 ? 7.7 : 4.4)}
      \draw (\topx,2.87)--(2.2*\i,1.76);
      \fill (\topx,2.87) circle (1.85pt);
      \begin{scope}[xshift={2.2*\i cm}]
        \draw (-.66,0)--(-.33,.86)--(0,0)
              (-.33,.86)--(0,1.76)--(.66,0);
        \fill (-.33,.86) circle (1.85pt) (0,1.76) circle (1.85pt);
        \foreach \x/\v in {-.66/u,0/m,.66/w}{
          \fill (\x,0) circle (1.85pt);
          \node[below=2pt,font=\small,inner sep=1pt] at (\x,0) {$\v_{\i}$};
        }
      \end{scope}
    }
  \end{scope}
\end{tikzpicture}
\caption{The subdivided pentagonal prism and its tree certificate. Rung $i$ runs from $u_i$ on the outer rim through $m_i$ to $w_i$ on the inner rim. The tree groups $u_i$ with $m_i$ first. Its two horizontal edges separate consecutive pairs of complete rungs from the other three.}
\label{fig:tree}
\end{figure}
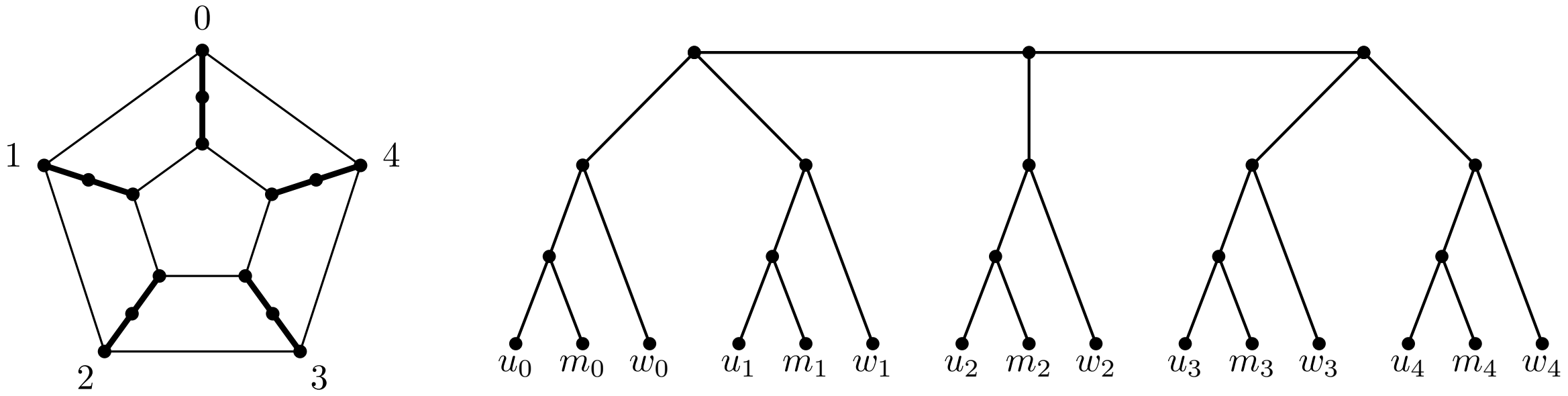

\Needspace{7\baselineskip}
\begin{proposition}[Incomparability]\label{prop:incomparable}
Neither the short-trail condition nor the cycle-cut condition implies the other, even for unique subtour LP optima of metric instances.
\end{proposition}
\begin{proof}
\emph{Cycle cuts only.} For odd $r\ge5$, subdivide every rung once, writing it as $u_i,m_i,w_i$ for $0\le i<r$ (Figure~\ref{fig:tree}). This point satisfies the cycle-cut condition by the tree above and admits no short-trail partition by Section~\ref{sec:subdivision}.

Give the $2r$ unit edges $U$ cost two, rim edges cost three and all remaining pairs $Z$ cost four. These costs are metric since $4\le 2+2$. Any feasible $y$ has total edge value $3r$, so its cost is
\[
  9r-y(U)+y(Z)\ \ge\ 7r .
\]
The prism point attains equality. Since $y_e\le1$ for every edge, equality forces $y_e=1$ on $U$ and $y_e=0$ on $Z$. The remaining values sum to one at each rim vertex, so oddness forces them all to be $1/2$. Thus the point is uniquely optimal and extreme.

\emph{Short trails only.} Take $p=q=3$ in Proposition~\ref{prop:chains}. The resulting $24$-vertex square point is uniquely optimal and fails the cycle-cut condition. Corollary~\ref{cor:short} supplies its partition.
\end{proof}

The cheapest Hamiltonian cycle in the odd prism metric costs $7r+1$. Integrality of the costs and uniqueness of the fractional optimum give the lower bound. Starting at $u_0$, traverse the rungs in order, alternating directions and joining successive rungs by rim edges. Close from $w_{r-1}$ to $u_0$. The cost is $4r+3(r-1)+4=7r+1$.

For $r=5$ the LP and Hamiltonian optima are $35$ and $36$. The ancillary script \texttt{check\_scope.py} finds $70$ tight shores and verifies that all $55$ nonsingletons split. It also checks extremality, the absence of a partition and the Hamiltonian optimum.

\paragraph{Midpoint examples.}
We record two smaller witnesses to explain the role of uniqueness in Proposition~\ref{prop:incomparable}. Each point below is the midpoint of two Hamiltonian cycles. Hence for any costs $w$ the cheaper cycle costs at most $w\cdot x$. We list each cycle in cyclic order.

On the octahedron $K_{2,2,2}$ give each edge value $1/2$. Label its parts $\{a_0,a_1\},\{b_0,b_1\},\{c_0,c_1\}$. The triangles $a_i b_j c_k$ with even $i+j+k$ partition the edges. A shore of size two or three has at least six crossing edges, so the complement of a singleton cannot split into two smaller tight shores. The two Hamiltonian cycles below also partition the edges.
\[
 (a_0,b_0,a_1,c_0,b_1,c_1),\qquad (a_0,b_1,a_1,c_1,b_0,c_0).
\]
Conversely, take a half-hexagon $h_0,\ldots,h_5$ and unit paths $h_i,m_i,h_{i+3}$ for $i=0,1,2$. The two cycles
\[
 (h_0,h_1,m_1,h_4,h_5,m_2,h_2,h_3,m_0),\qquad
 (h_0,m_0,h_3,h_4,m_1,h_1,h_2,m_2,h_5)
\]
average to this point, proving feasibility. Corollary~\ref{prop:subdivision} excludes short trails. The three path vertex sets form the branches of a trivalent tree. In each branch group $h_i$ with $m_i$ first. Both the pair and the triple are tight, so Lemma~\ref{lem:tree} applies.

For a prism with even $r$, number the rungs cyclically and index each rim edge from $i$ to $i+1$ by $i$. Take all rungs, the even edges of one rim and the odd edges of the other. Contracting the rungs gives a single cycle, so these edges form a Hamiltonian cycle. Swapping the rim matchings gives a second Hamiltonian cycle, and the two average to $x$.

\Needspace{11\baselineskip}
\section{Square points outside the cycle-cut class}
\label{sec:squares}
A \emph{unit pair} is the set of endpoints of a unit edge. Our census shows that an extreme half-integral square point outside the cycle-cut class needs at least $24$ vertices. The example attaining this minimum has LP value $60$ and Hamiltonian optimum $63$, a ratio of $1.05$. It separates the two classes and extends to arbitrarily many squares.

\subsection{A three-square example}
In both constructions all maximal unit paths have length one. Number corners consecutively around each square, starting at $0,4,8,\ldots$. Thus corner $v$ has local coordinate $v\bmod 4$. Take three squares with unit edges
\[
 (0,4),\ (1,5),\ (2,8),\ (3,10),\ (6,9),\ (7,11).
\]
Each pair of squares has two links. With no split square a nontrivial cut crosses four units. With one split, either the two intact squares lie apart and at least two units cross, or they lie together and at least one unit crosses. The split square contributes at least one. Two or more splits alone supply capacity two, proving feasibility.

A tight cut splits one or two squares, since three splits contribute at least three. With one split the intact squares must lie together and just one corner can lie opposite them. With two splits no unit crosses. The shore away from the intact square consists of one or both links between the split squares. Taking both requires adjacent corners on each square, since opposite corners alone contribute two. Only $Q=\{0,1,4,5\}$ works. Thus the tight shores are the singletons, the six unit pairs, $Q$ and their complements. Every proper tight subset of $V\setminus Q$ has size at most two, so two cannot cover it. The point is nonextreme, since a small alternating perturbation on the last square preserves all tight cuts. The script \texttt{check\_example.py} verifies the list of shores.

\subsection{Why six squares?}\label{sec:census}
\begin{lemma}[Subdivision]\label{lem:subdivision}
Subdividing a unit edge into two units preserves feasibility, extremality and the cycle-cut condition in both directions.
\end{lemma}
\begin{proof}
Replace $uv$ by $uz,zv$. Lift a cut of $V$ by placing $z$ on either side. Its capacity increases by two if $z$ lies opposite both $u,v$ and is unchanged otherwise. Only the cut isolating $z$ has no old cut. This proves feasibility in both directions. The faces $x_{uv}=1$ and $x_{uz}=x_{zv}=1$ of the two subtour polytopes are affinely isomorphic by subdivision, since the degree at $z$ forces all its other entries to zero and the cut of $\{u,v,z\}$ forces $x_{uv}=0$ in the new point. This proves the extremality claim.

\Needspace{5\baselineskip}
Suppose the old point satisfies the cycle-cut condition. For a tight lift $S'$ of a nonsingleton shore $S$ of $V$, take a split $S=A\cup B$. Add $z$ to each part meeting $\{u,v\}$ if $z\in S'$. The cut calculation shows that both lifted parts are tight and proper and that they cover $S'$. A two-vertex lift of a singleton splits into singletons. The remaining nonsingleton shore $V$ splits into $V\setminus\{u\}$ and $V\setminus\{v\}$.

Conversely, lift each nonsingleton tight $S$ by including $z$ exactly when $u,v\in S$. This is its smallest tight lift. Neither part of a split can restrict to all of $S$. Nor can one restrict to the empty set, since the other would then cover $S$. Restriction thus gives a split of $S$ into smaller tight shores.
\end{proof}

If there is a square, every maximal unit path joins two distinct corners. They cannot be adjacent on a square, since then the cut of the path's vertex set would have capacity one. Suppressing internal vertices therefore gives a perfect matching of the corners disjoint from the square sides. \emph{Unit diagonals within a square are allowed.} With no squares the point is a Hamiltonian cycle, whose tight intervals split directly.

\begin{table}[!htb]
\centering\small
\caption{Square points up to isomorphisms preserving edge values, with all maximal unit paths of length one. The outside columns count points that fail the cycle-cut condition.}
\label{tab:square}
\begin{tabular}{c rrrr rr}
\toprule
&\multicolumn{4}{c}{Diagonals allowed}&\multicolumn{2}{c}{No diagonals}\\
\cmidrule(lr){2-5}\cmidrule(lr){6-7}
Squares & Feasible & Outside & Extreme & Extreme and outside & Feasible & Outside\\
\midrule
1 & 1 & 0 & 0 & 0 & 0 & 0\\
2 & 3 & 0 & 0 & 0 & 2 & 0\\
3 & 9 & 3 & 2 & 0 & 5 & 3\\
4 & 38 & 20 & 2 & 0 & 20 & 15\\
5 & 206 & 150 & 2 & 0 & 94 & 85\\
6 & 1,621 & 1,387 & 8 & 3 & 692 & 660\\
\bottomrule
\end{tabular}
\end{table}

\paragraph{Enumeration.}
Contract each square and pair its four incidences in either of the two adjacent pairings. If two circuits meet, switching the pairing there merges them. Connectedness thus gives one circuit visiting each square twice. Enumerate cyclic words with two occurrences of each of $s$ symbols. By symmetry, the first visit to each square enters at $0$ and leaves at $1$. Try both orders of $2,3$ on the second visit. Match each exit to the next entry, rejecting square sides. Identify matchings under permutations of the squares and independent rotations and reflections of each square.

Enumerate nonempty proper shores with at most four crossing half-edges. All others have capacity greater than two. Reject any point with a cut below two and test each nonsingleton tight shore for a split into two smaller tight shores.

\Needspace{6\baselineskip}
A two-sided feasible perturbation fixes the zeros and units. The degree equations leave one alternating displacement per square. All slack inequalities tolerate small displacements. Thus extremality is equivalent to rank $s$ over $\mathbb Q$ of the tight-cut equations on these displacements. Extremality is equivalent to unique optimality for some metric. Adding a large constant to every edge cost makes any exposing objective metric and preserves its minimizers because every feasible point has total edge value $n$.

\paragraph{Minimum order.}
For each $s=3,4,5$ the only extreme classes are a ring of squares and its twisted version. Join corners $2,3$ to $0,1$ of the next square in order, reversing just the last join for the twist. Both classes satisfy the cycle-cut condition. Table~\ref{tab:square}, computed by \texttt{check\_extreme.py}, shows that $s=6$ is the first size with extreme classes outside it. There are exactly three. By Lemma~\ref{lem:subdivision} the lower bound holds for arbitrary unit path lengths. Since each square uses four vertices, the minimum order is $24$.

\subsection{Two chains of squares}\label{sec:unique}
\begin{proposition}\label{prop:chains}
For all integers $p,q\ge3$ there is a metric instance on $4s$ vertices, $s=p+q$, whose unique subtour LP optimum is a square point outside the cycle-cut class. Its LP value is $10s$.
\end{proposition}
\begin{proof}
Form chains of $p$ and $q$ squares. Number the corners consecutively along the first chain and then the second. In each chain join local corners $2,3$ of each square except the last to corners $0,1$ of the next, respectively, by unit edges. Set $a=4p-2$ and $b=4s-2$. The four remaining unit edges are
\[
  (0,a+2),\quad (1,b),\quad (a,a+3),\quad (a+1,b+1).
\]
They link each end square of the first chain to each end square of the second (Figure~\ref{fig:chains}).

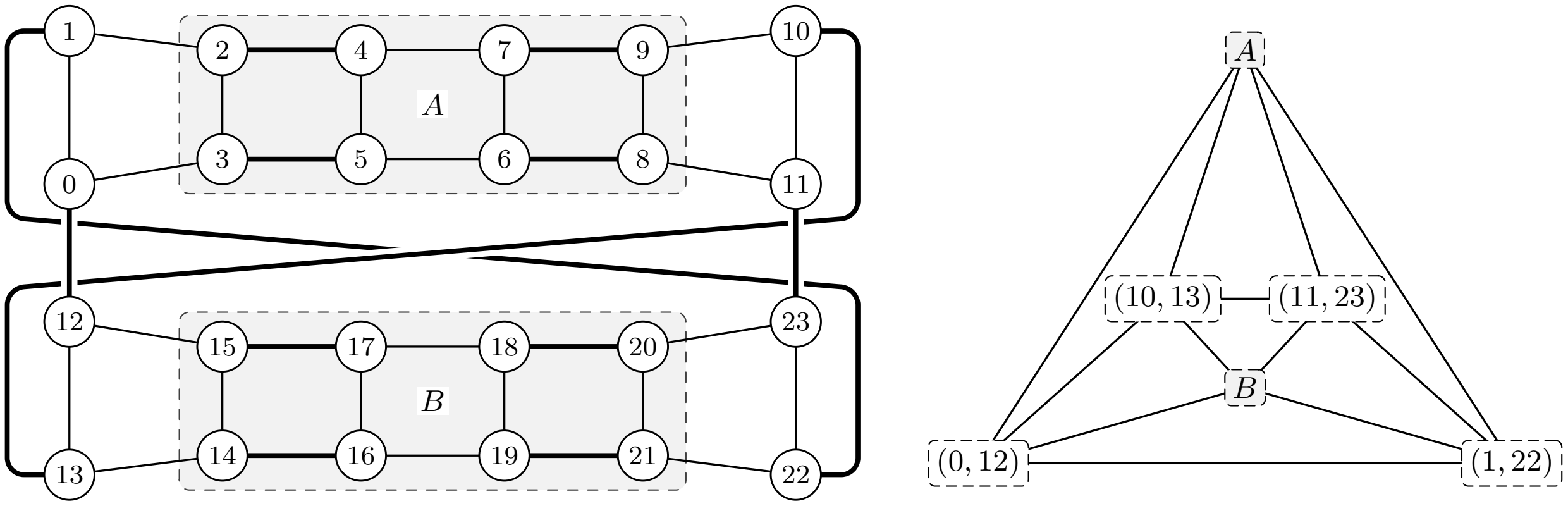
\begin{figure}[!htb]
\centering
\begin{tikzpicture}[line cap=round,line join=round,font=\footnotesize,
  unit/.style={line width=1.45pt},side/.style={line width=.62pt},
  block/.style={rounded corners=3pt,thin,dashed,draw=black!75,fill=black!5},
  dot/.style={circle,draw=black,fill=white,line width=.55pt,inner sep=.55pt,minimum size=5.25mm,font=\scriptsize},
  pair/.style={draw,densely dashed,rounded corners=2pt,fill=white,inner sep=2.3pt}]
  \foreach \y/\name in {1.55/A,-1.55/B}{
    \draw[block] (1.15,\y-.93) rectangle (6.45,\y+.93);
    \node[fill=white,inner sep=1pt] at (3.8,\y) {$\name$};
  }
  \foreach \i/\x/\y in {0/0/.72,1/0/2.32,2/1.6/2.12,3/1.6/.98,4/3.05/2.12,5/3.05/.98,6/4.55/.98,7/4.55/2.12,8/6/.98,9/6/2.12,10/7.6/2.32,11/7.6/.72,12/0/-.72,13/0/-2.32,14/1.6/-2.12,15/1.6/-.98,16/3.05/-2.12,17/3.05/-.98,18/4.55/-.98,19/4.55/-2.12,20/6/-.98,21/6/-2.12,22/7.6/-2.32,23/7.6/-.72}{
    \coordinate (v\i) at (\x,\y);
  }
  \foreach \a/\b/\c/\d in {0/1/2/3,4/5/6/7,8/9/10/11,12/13/14/15,16/17/18/19,20/21/22/23}{
    \draw[side] (v\a)--(v\b)--(v\c)--(v\d)--cycle;
  }
  \foreach \a/\b in {2/4,3/5,6/8,7/9,14/16,15/17,18/20,19/21,0/12,11/23}{
    \draw[unit] (v\a)--(v\b);
  }
  \draw[unit,rounded corners=5pt] (v1)--(-.65,2.32)--(-.65,.37)--(8.25,-.37)--(8.25,-2.32)--(v22);
  \draw[unit,rounded corners=5pt,preaction={draw=white,line width=4.8pt}]
     (v10)--(8.25,2.32)--(8.25,.37)--(-.65,-.37)--(-.65,-2.32)--(v13);
  \foreach \a/\b in {0/12,11/23}{
    \draw[unit,preaction={draw=white,line width=4.8pt}] (v\a)--(v\b);
  }
  \foreach \i in {0,...,23}{\node[dot] at (v\i) {$\i$};}
  \begin{scope}[xshift=12.3cm]
    \coordinate (t) at (0,2.12);
    \coordinate (b) at (0,-1.41);
    \coordinate (l) at (-2.79,-2.20);
    \coordinate (r) at (2.79,-2.20);
    \coordinate (s) at (.86,-.48);
    \coordinate (q) at (-.86,-.48);
    \draw[side] (l)--(r)--(s)--(q)--cycle;
    \foreach \a in {l,r,s,q}{\draw[side] (t)--(\a)--(b);}
    \node[pair] at (l) {$(0,12)$};
    \node[pair] at (r) {$(1,22)$};
    \node[pair] at (s) {$(11,23)$};
    \node[pair] at (q) {$(10,13)$};
    \node[pair,fill=black!5] at (t) {$A$};
    \node[pair,fill=black!5] at (b) {$B$};
  \end{scope}
\end{tikzpicture}
\caption{The two chains for $p=q=3$. Thin edges have value $1/2$ and heavy edges value one. Each shaded block $A$ or $B$ is the union of one chain's junctions. Contracting them and the four linking unit pairs gives the octahedron on the right.}
\label{fig:chains}
\end{figure}

\emph{Feasibility.}
Contracting the squares gives two paths with doubled edges and a $K_{2,2}$ on their ends. This graph is bridgeless and remains connected after deleting any vertex, since it contains a spanning cycle. With no split square at least two units cross. With one split, no crossing unit would force all intact squares, then all corners of the split square, to lie together. Thus a unit crosses in addition to at least two half-edges. At least two splits already give capacity two.

\Needspace{6\baselineskip}
\emph{Metric and uniqueness.}
In each chain index the squares from $1$ in chain order. Let $J_i$ be the \emph{junction} consisting of the four endpoints of the two units between squares $i$ and $i+1$. Each interval $J_i\cup\cdots\cup J_{j-1}$ is tight. Only its two boundary squares $i,j$ split, each contributing one, and no unit crosses.

Give support edges cost one and all other pairs cost two. Add the cut semimetric (one across the cut, zero otherwise) of each of the $2s$ unit pairs, the $s-2$ junctions and the union $J_1\cup J_2$ in each chain. This sum of a metric and cut semimetrics is metric. The degree equations give base cost at least $4s$, and the $3s$ cuts add at least $6s$. Our point attains both bounds.

Equality confines any optimum $y$ to the support and gives $4-2y_{uv}=y(\delta(\{u,v\}))=2$ for every unit $uv$. On square $i$ the degrees therefore give a common value $r_i$ on local edges $(1,2),(3,0)$ and $1-r_i$ on the other two. The interval from $J_i$ through $J_{j-1}$ thus has capacity $2(r_i+r_j)$. The charged cuts in each chain give
\[
  r_i+r_{i+1}=1\quad\text{for every consecutive pair},\qquad r_1+r_3=1.
\]
The first three values must all equal $1/2$, and the consecutive equations propagate this along the chain. This proves uniqueness.

\emph{The octahedron.}
Take as blocks the union of all junctions in each chain and the four linking unit pairs. These six tight sets partition $V$. In $2x$ each chain block has one edge to each linking pair, while the four pairs form a four-cycle. Contracting the blocks gives the octahedron of Section~\ref{sec:cyclecuts}, with the two chain blocks at opposite vertices.

Let $W$ be the complement of any block. It is tight. Suppose a tight $S\subsetneq W$ meets two to four blocks. Taking its union with each touched block preserves tightness by cut submodularity, since the intersection is nonempty and the union stays in $W$. But no union of two to four blocks is tight in the octahedron. If $S$ meets all five blocks in $W$, it meets some block $C$ only partly. Write $f(T)=x(\delta(T))$. By posimodularity,
\[
 f(S\setminus C)+f(C\setminus S)\le f(S)+f(C)=4.
\]
Both differences are nonempty, so $S\setminus C$ is tight and meets exactly four blocks, again impossible. Thus every proper tight subset of $W$ lies in a single block. Two such sets cannot cover all five.
\end{proof}

For any root, omit its block to form $W$. No tight cut crosses a block, since intersecting its two sides with the block complement would split that complement into two tight shores by submodularity. Thus $W$ is critical and its five blocks are its maximal critical subsets. The octahedron gives a degree cut at $W$ in the hierarchy of Jin, Klein and Williamson~\cite[Definitions~3--6, Facts~4--5]{jkw}, whichever root is chosen.

\paragraph{The smallest instance.}
For $p=q=3$ the point has $84$ tight shores. Exactly the six block complements fail to split. Reversing the order of the two unit connections at the first junction of neither, one or both chains gives precisely the three extreme classes outside cycle cuts in Table~\ref{tab:square}.

For the wiring in Figure~\ref{fig:chains} the minimum Hamiltonian cost is $63$. We verified this by a subset dynamic program. Omitting a unit increases its pair-cut contribution from two to four, so a Hamiltonian cycle omitting two or more units costs at least $64$. Exempt each of the twelve units in turn and require the other eleven. Treat these eleven paths and the two free vertices as thirteen objects. Fix the first path and its orientation. For each subset of the remaining objects and each last endpoint, minimize the cost of visiting that subset by appending one object in either orientation. Close the path back to its start. All twelve minima are $63$. The script \texttt{check\_chains.py} gives a minimizing cycle and checks the construction also for $(3,4),(4,4)$ and $(3,5)$.

\Needspace{9\baselineskip}
\subsection{Comparison with sparse optima}
Villa, Vercesi, Barta and Mastrolilli prove the $4/3$ bound for metric instances admitting an LP optimum with at most $n+6$ positive entries~\cite{villa6} and extend it to $n+8$ in a preprint~\cite{villa8}. A square point with $s$ squares has $|\operatorname{supp}(x)|=n+2s$, since $\sum_e x_e=n$ and $4s$ entries have value $1/2$. The thresholds reach three and four squares, respectively. In Proposition~\ref{prop:chains} the smallest instance has $36=24+12$ positive entries. For any fixed $k$, the family exceeds $n+k$ once $2s>k$. Uniqueness rules out a sparser optimum.

\section{Short-trail coverage on regular supports}
\label{sec:coverage}
Through order twelve (Tables~\ref{tab:cubic} and~\ref{tab:quartic}), moving from Corollary~\ref{cor:short} to Theorem~\ref{thm:main} raises coverage from $16$ to $117$ of $774$ cubic inputs and from zero to $545$ of $1{,}653$ four-regular graphs. The counts measure how often the construction applies. For $6\le n\le12$ the $4/3$ bound already follows from Cook, Hougardy and Petrich~\cite[Table~4]{chp}. At $n=5$, $K_5$ decomposes into two Hamiltonian cycles.

\Needspace{24\baselineskip}
\subsection{Cubic supports}\label{sec:cubic}
For each simple three-edge-connected cubic graph $H$ of order $6$, $8$, $10$ or $12$ up to isomorphism, we assign value one to a perfect matching $M$ and $1/2$ to all other edges. Every such point is feasible. A three-edge cut has odd shores and therefore meets $M$, and every larger cut has capacity at least two. Each point has $3n/2\le n+6$ positive entries, so the sparse bound of Villa et al.~\cite{villa6} also applies whenever it is LP-optimal.

This omits feasible supports with two-edge cuts, which must consist of units. For example, add a unit diagonal to each of two disjoint half-squares and match the remaining corners across the squares by two units. A cut splitting neither or both squares has capacity at least two. If only one splits and no unit crosses, opposite corners stay together in pairs, so all four half-edges cross.

Table~\ref{tab:cubic} counts all perfect matchings of one representative of $H$ and their orbits under $\operatorname{Aut}(H)$. The orbits are the isomorphism classes preserving edge values, as in Section~\ref{sec:squares}. The six perfect matchings of $K_{3,3}$ form one orbit. We tested extremality by checking for full column rank over $\mathbb{Q}$ of the tight cuts, including degree equations, restricted to the support.

\begin{table}[!ht]
\centering
\caption{Coverage on cubic supports. Theorem~\ref{thm:main} includes the cases of Corollary~\ref{cor:short}.}
\label{tab:cubic}
\setlength{\tabcolsep}{4.5pt}
\begin{tabular}{@{}rr rrr rrr rrr@{}}
\toprule
& & \multicolumn{3}{c}{All matchings} & \multicolumn{3}{c}{Matching orbits} & \multicolumn{3}{c}{Extreme orbits}\\
\cmidrule(lr){3-5}\cmidrule(lr){6-8}\cmidrule(l){9-11}
Order & Graphs & Total & Cor.~\ref{cor:short} & Thm.~\ref{thm:main} & Total & Cor.~\ref{cor:short} & Thm.~\ref{thm:main} & Total & Cor.~\ref{cor:short} & Thm.~\ref{thm:main}\\
\midrule
6  &  2 &  10 &  1 &  10 &   3 &  1 &  3 &   1 & 1 &  1\\
8  &  4 &  27 &  5 &  19 &   9 &  2 &  7 &   4 & 0 &  4\\
10 & 14 & 116 &  2 &  30 &  43 &  2 & 13 &  22 & 1 &  9\\
12 & 57 & 621 &  8 &  58 & 301 &  6 & 29 & 170 & 3 & 16\\
\midrule
Total & 77 & 774 & 16 & 117 & 356 & 11 & 52 & 197 & 5 & 30\\
\bottomrule
\end{tabular}
\end{table}

Of the $52$ covered orbits, $30$ are extreme. Corollary~\ref{cor:short} covers five of these, and all other $25$ satisfy the cycle-cut condition~\cite{jkw}. Counting all matchings, coverage falls from $10/10$ at order six to $58/621$ ($9.3\%$) at order twelve. Replacing all units by paths of length two or three leaves just the $16$ inputs of Corollary~\ref{cor:short}, as Corollary~\ref{prop:subdivision} predicts.

\Needspace{11\baselineskip}
\paragraph{When splitting is essential.}
Take a half-triangle $t_0t_1t_2$ and three half-pentagons $a_i b_i c_i d_i e_i$, with indices modulo three. The units are $a_i t_i$, $b_i e_i$ and $d_i c_{i+1}$ for $i=0,1,2$. Keep the triangle and split the two copies of each $b_i e_i$ between the triangle $a_i b_i e_i$ and the square $b_i c_i d_i e_i$. The other six units give digons. Without splitting any unit we would have to use the pentagons intact.

To check feasibility, contract the four half-cycles. Ignoring loops gives $K_4$, so a cut splitting none crosses at least three units. Splitting two or more cycles gives capacity at least two. If exactly one splits and no unit crosses, the other three lie together. Their unit neighbors lie with them. Only $b_i,e_i$ on a split pentagon can lie opposite. Their unit keeps them together, so all four incident half-edges cross.

Contract the six blocks $A_i=\{t_i,a_i,b_i,e_i\}$ and $D_i=\{d_i,c_{i+1}\}$ in $2x$. The $A_i$ form a triangle, as do the $D_i$, and $A_i$ also meets $D_i$ and $D_{i-1}$ by one edge each. Thus every block is tight and the quotient is the octahedron. The block-complement argument of Proposition~\ref{prop:chains} excludes cycle cuts.

Allow arbitrary subdivisions of the six digon units, using a digon on each segment. Lemma~\ref{lem:subdivision} preserves feasibility and failure of cycle cuts. For every $n\ge18$ there are $n-9$ units and $18$ half-edges, hence $n+9$ positive entries. Give units cost two, half-edges three and other pairs four. The LP value is $3n-(n-9)=2n+9$. Equality requires all units and no edge outside the support. The four odd half-cycles then force the unique optimum.

At $n=18$ the bound $26/21$ for half-integral vertices applies~\cite[Table~4]{chp}. For $n\ge19$ these examples lie beyond that enumeration as well as both sparse-support thresholds.

The Hamiltonian optimum is $2n+11$. Each omitted unit or edge used outside the support adds one to the LP value and touches at most two half-cycles. On any untouched odd cycle the tour would have to select a perfect matching. Thus at least two changes are necessary. This cyclic order costs $47$ at $n=18$ and uses every unit, so each subdivision raises its cost by two.
\[
 t_0\,a_0\,b_0\,e_0\,d_0\,c_1\,b_1\,e_1\,a_1\,t_1\,t_2\,a_2\,b_2\,e_2\,d_2\,c_0\,d_1\,c_2 .
\]

\subsection{Four-regular supports with no proper tight sets}
\label{sec:regular}
Assign $1/2$ to each edge of a simple four-regular graph $H$. Table~\ref{tab:quartic} counts isomorphism classes with all cuts of size at least six when both shores have size at least two. As cuts are even, this is the degree-cut case. No such point is extreme. On its $2n$ positive coordinates the only tight constraints are the $n$ degree equations up to complementation. Four half-edges meet at each vertex, excluding Corollary~\ref{cor:short}. Here $2x=H$, so Theorem~\ref{thm:main} requires an edge partition into triangles and four-cycles.

\begin{table}[!ht]
\centering
\caption{Simple four-regular supports with no proper tight sets.}
\label{tab:quartic}
\begin{tabular}{@{}lrrrrrrrrr@{}}
\toprule
Order & 5 & 6 & 7 & 8 & 9 & 10 & 11 & 12 & Total\\
\midrule
Graphs & 1 & 1 & 2 & 5 & 14 & 49 & 227 & 1,354 & 1,653\\
Short-trail partition & 1 & 1 & 2 & 5 & 12 & 33 & 129 & 362 & 545\\
\bottomrule
\end{tabular}
\end{table}

Coverage falls from $100\%$ through order eight to $362/1{,}354$ ($26.7\%$) at order twelve. In both censuses, only unit edges can form digons (Section~\ref{sec:recognition}), so a partition requires every half-edge to lie on a triangle or four-cycle. This rules out girth at least five. At order twelve, $60$ cubic inputs pass this test and $58$ admit a partition. Among the four-regular graphs of order twelve, $1{,}144$ pass the test. Thus $782$ have a short cycle through every edge but no partition into such cycles.

Every one of the $1{,}653$ graphs in Table~\ref{tab:quartic} decomposes into two Hamiltonian cycles. Thus $x$ is their midpoint and the cheaper cycle costs at most $w\cdot x$. To see why a rounding bound matters at larger orders, we construct supports that have no Hamiltonian cycle at all.

For the general degree-cut case, Haddadan and Newman~\cite{hn} obtained $3/2-1/42=31/21\approx 1.4762$ for even $n$. Klein and Taziki~\cite[Theorem~1.2]{kt} give $1.4671$ for even $n$ and $1.4671+O(1/n)$ for odd $n$. With a short-trail partition, Theorem~\ref{thm:main} gives $4/3$ for either parity under any metric.

\paragraph{An infinite family.}
In the construction of Section~\ref{sec:recognition}, take a simple three-vertex-connected root $F$ with degrees in $\{3,4\}$ and any cyclic orders. Write $H$ for the resulting graph on $E(F)$. The cycles at the vertices of $F$ partition $E(H)$. Since two edges of $F$ meet at most once, $H$ is simple. Each vertex of $H$ lies on two cycles, one per endpoint, so $H$ is four-regular.

Color the edges of $F$ by the two shores of a cut of $H$, with at least two edges of each color. Let $X$ be the set of vertices incident to both colors. If $|X|\le2$, at most one edge lies inside $X$. Each color then occurs outside $X$, where every vertex is monochromatic. Thus $F-X$ is disconnected, a contradiction. Each vertex of $X$ contributes at least two crossing edges of its cycle, so the cut has size at least $2|X|\ge6$.

For cubic $F$ this gives $H=L(F)$, the line graph, with one triangle per vertex of $F$. To see why squares can be necessary, add a chord joining two vertices at distance three on one rim of the prism $C_k\mathbin{\square} K_2$, $k\ge6$. This root remains three-vertex-connected and triangle-free. Its chord endpoints give two squares. No edge of either square lies on a triangle in $H$, since three pairwise incident root edges must share a vertex and we used a four-cycle there.

\paragraph{Non-Hamiltonian supports.}
Start with a simple three-vertex-connected cubic graph $R$ with no Hamiltonian cycle, for instance the Petersen graph. Expand each vertex to a triangle, attaching its three old edges to distinct corners. Call the resulting cubic graph $F$. Each expansion preserves three-vertex-connectivity. If no triangle corner is deleted, contract the triangle. If one or two are deleted, the old graph minus the expanded vertex and at most one other vertex is connected, and the surviving corners remain attached to it.

In $H=L(F)$ the three sides of each expansion triangle form a block of three vertices. Let $U$ consist of the remaining vertices, one per edge of $R$. Each has neighbors only in its two endpoint blocks. In any closed spanning walk in $H$, record the blocks in cyclic order, skipping $U$. Each change of block passes through a vertex of $U$. If none were repeated, these changes would give a connected spanning even subgraph of $R$, hence a Hamiltonian cycle since $R$ is cubic. Thus every such walk repeats a vertex of $U$, and $H$ is non-Hamiltonian.

Expanding one vertex of $R$ preserves non-Hamiltonicity, since a Hamiltonian cycle would cross the triangle cut twice and contract to one in $R$. Starting with Petersen and performing $j$ such expansions gives $|V(R)|=10+2j$. Expanding all vertices then gives $|V(F)|=3|V(R)|$, so $n=9|V(R)|/2=45+9j$ for every $j\ge0$.

\paragraph{Weighted metrics.}
Give each vertex $v$ of $H$ a positive weight $\pi_v$ and each edge $uv$ length $\pi_u+\pi_v$. In the shortest-path metric $w$, every distance between distinct vertices is at least the sum of their weights, with equality on $E(H)$. The degree equations give $\mathrm{LP}(w)=2\sum_v\pi_v$, attained by $x$. Expand a Hamiltonian cycle into a closed spanning walk in $H$. Each visit to $v$ costs $2\pi_v$, counting the walk cyclically. The repeated visit in $U$ gives
\[
 \mathrm{OPT}(w)\ge \mathrm{LP}(w)+2\min_{u\in U}\pi_u .
\]
For $n=45$, take $\pi=2$ on the $15$ vertices of $U$ and $\pi=1$ elsewhere. The metric is not graphic even up to scaling, since pairs at minimum distance induce only the ten disjoint triangles and leave $U$ isolated. The endpoints of the Hamiltonian path in the ancillary files share a neighbor in $U$ (Section~\ref{sec:verification}). Closing through that neighbor gives equality, with LP value $120$ and tour cost $124$.

\Needspace{10\baselineskip}
\subsection{Verification}
\label{sec:verification}
See \texttt{anc/README.txt} for commands and expected results. The script \texttt{gen.py} builds regular adjacency matrices by rows and tests cuts on the lexicographic maximum of each class. We tested extremality with \texttt{check\_orbits.py}. The script \texttt{check\_family.py} checks the line graphs of all $78$ nonisomorphic simple $3$-vertex-connected cubic graphs of order at most twelve.

The script \texttt{check\_overlap.py} verifies the cycle-cut condition on all $25$ additional extreme orbits and splits each graph in Table~\ref{tab:quartic} into two Hamiltonian cycles. The script \texttt{check\_separation.py} checks the examples on $18$ and $45$ vertices, including both tour costs.

\Needspace{7\baselineskip}
The tour counts depend on the choices in \texttt{check.py}. It uses the stored edge order followed by the second copies of the units. A depth-first search tries cycles through the least unused copy in incidence order and keeps the first complete partition. In site order it takes the first valid smoothing, trying $(0,1),(2,3)$ before $(0,3),(1,2)$. Starting at marker zero, it processes the first available triangle or link in the resulting list, preferring the listed direction when both ends are reached.

For each of the $117+545$ successful inputs, counting all cubic matchings, the script enumerates every perfect matching of the resulting graph $B$. All $6{,}096$ projected tours ($1{,}046$ cubic and $5{,}050$ four-regular) were connected with even degrees. We checked the means separately by evaluating the affine formulas at the uniform fractional matching $1/3$.

For cubic inputs we counted each pair of a tour and an original unit edge once. Of $5{,}684$ pairs, $199$ gave multiplicity zero and $311$ gave three, attaining both bounds in Proposition~\ref{prop:projected}.

\Needspace{6\baselineskip}
\paragraph{Further questions.}
Can one recognize a short-trail partition in polynomial time when squares are allowed? If we allow trails of length five, can we still obtain a distribution of tours with mean multiplicities exactly $4x/3$ as in Theorem~\ref{thm:main}?

Fast~\cite[Theorem~4.1]{fast} studies instances where the subtour and fractional $2$-matching LPs have a common optimum whose half-edges form disjoint triangles and pentagons. He reports a tour of cost strictly below $3\mathrm{LP}(w)/2$, and at most $17\mathrm{LP}(w)/12$ if every unit path has at least two edges. These bounds concern the cost of a single tour.

A pentagon needs four sides to connect its corners internally, while the target mean gives only $5\cdot(2/3)=10/3$ copies. As at a square, some connections must come from outside. The five ports cannot all be paired into links. One could leave three ports together and pair the other two, but this would require a local rule that respects both possible visit orders.

\Needspace{8\baselineskip}
\section*{AI disclosure}
\addcontentsline{toc}{section}{AI disclosure}
This work arose from extensive interaction with OpenAI’s ChatGPT and Anthropic’s Claude. I coordinated the investigation and exercised my judgment in deciding which research directions to pursue. The general strategy of constructing a cubic graph, applying Edmonds’ perfect matching theorem, and using an affine lift was developed by ChatGPT and Claude. ChatGPT played a central role in turning this strategy into a proof. In particular, it proposed using one pairing at each square for the search and the complementary pairing for the matching graph. I also used ChatGPT for computational experiments and manuscript preparation, and Claude to check arguments and review drafts. I take full responsibility for the contents of this paper.

\Needspace{12\baselineskip}
\phantomsection

\end{document}